\documentclass[11pt]{article}

\usepackage[makeroom]{cancel}
\usepackage{color}
\usepackage{graphicx}
\usepackage{amsmath}
\usepackage{amssymb}
\usepackage{xspace}
\usepackage[small]{subfigure}
\usepackage[numbers,compress]{natbib}
\usepackage[hyperfootnotes=false]{hyperref}
\usepackage{tcolorbox}
\usepackage{comment}

\newlength{\fighskip} \fighskip=2pt
\newlength{\figvskip} \figvskip=3pt

\usepackage{mciteplus} 
\usepackage{dcolumn}
\usepackage{bm}
\usepackage{verbatim}
\usepackage{amscd}
\usepackage{amsfonts}
\usepackage{setspace}
\usepackage{amsthm}
\usepackage{enumerate}
\usepackage{mathtools}
\usepackage{physics} 

\theoremstyle{plain}
\newtheorem{theorem}{Theorem}
\theoremstyle{plain}
\newtheorem{lemma}{Lemma}
\theoremstyle{conjecture}

\theoremstyle{observation}

\theoremstyle{definition}

\theoremstyle{corollary}
\newtheorem{corollary}{Corollary}
\theoremstyle{definition}

\theoremstyle{definition}

\theoremstyle{result}
\newtheorem{definition}{Definition}
\theoremstyle{assumption}

\theoremstyle{definition}

\theoremstyle{problem}

\theoremstyle{fact}

\let\Tr\relax

\DeclareMathOperator{\Tr}{Tr}

\usepackage[normalem]{ulem}

\usepackage{xcolor}

\begin{document}

\title{\bf 
Linear interpolation of many-body quantum states \\ needs a long-range quantum channel}
\author{
Ryohei Kobayashi$^{1}$, Zhi Li$^{2}$, and Beni Yoshida$^{3,4}$ \\   [1em]
{\em \small $^1$Department of Applied Physics, University of Tokyo, Tokyo 113-8656, Japan}\\
{\em \small $^2$IBM Quantum, T.J. Watson Research Center, Yorktown Heights, NY 10598, USA} \\
{\em \small $^3$Perimeter Institute for Theoretical Physics, Waterloo, Ontario N2L 2Y5, Canada} \\
{\em \small $^4$Fundamental Quantum Science Program (FQSP), RIKEN, Wako 351-0198, Japan} 
}

\date{}

\maketitle

\begin{abstract}

Linear interpolation between two quantum states, $\rho(p)=(1-p)\rho_a+p\rho_b$, plays a fundamental role in quantum information theory.
Here, we revisit this elementary operation from the perspective of many-body physics.
We show that, when $\rho_a$ and $\rho_b$ have decaying connected correlations and are locally distinguishable, the mixing parameter $p$ cannot generally be changed by any finite-depth local quantum channel, 
\begin{align}
\rho(p)\not\longrightarrow\rho(q).\notag
\end{align}
Interestingly, this obstruction can arise even when the two endpoint states can be transformed into one another by depth-one local channels.
We establish four complementary theorems showing that generic changes of the mixing parameter require quantum channels of depth $\Omega(L)$.
These results suggest a resource-theoretic interpretation where probabilistic mixing is not generically a free operation under locality constraints.
We discuss implications for many-body physics, including local dynamics in first-order phase transitions and the classification of mixed-state quantum phases.
We also discuss implications for quantum gravity, where our results suggest a complexity-based resolution of an apparent conflict between the quantum extremal surface formula and the linearity of holographic entanglement entropy.

\end{abstract}

\tableofcontents

\section{Introduction}

Quantum information theory offers a wide variety of measures that quantify entanglement and quantum resources, with different operational interpretations~\cite{Horodecki:2009zz}. 
A desired property of such entanglement measures is that they behave \emph{naturally} under probabilistic mixing. 
Consider the linear interpolation of two states  $\rho_a$ and $\rho_b$: 
\begin{align}
\rho(p)=(1-p)\rho_a + p\rho_b,\qquad 0\leq p\leq1.
\end{align}
For any convex resource measure $E_M$, one requires that
\begin{align}
E_M(\rho(p))
\leq
(1-p)E_M(\rho_a)+pE_M(\rho_b)
\end{align}
where mixing does not produce additional resource. 
This property is satisfied by many standard quantities, including the relative entropy of entanglement, the entanglement of formation, and the negativity~\cite{VedralEtAl, BennettEtAl, VidalWerner}.
Other important information-theoretic quantities instead satisfy the opposite inequality. 
Most notably, the von Neumann entropy is concave, quantifying the additional uncertainty generated by mixing. 
Hence, linear interpolation is often considered as one of the most fundamental operations in quantum information theory.

A canonical example of how linear interpolation arises is the depolarizing channel.
Consider a $d$-dimensional Hilbert space with an initial state
$\rho_a=|0\rangle\langle0|$.
Applying the depolarizing channel $\mathcal{D}_p(\rho)
= (1-p)\rho+p\frac{I}{d}$ with $0\le p\le1$
produces the family of states
\begin{align}
\mathcal D_p(\rho_a)
=
(1-p)\rho_a+p\rho_b
\equiv
\rho(p),
\qquad \rho_a=|0\rangle\langle0| \qquad
\rho_b=\frac{I}{d}.
\end{align}
In finite-dimensional quantum mechanics, one can freely move along this interpolation.
Indeed, applying another depolarizing channel with a suitable parameter increases the mixing probability: $\mathcal D_{\lambda}\bigl(\rho(p)\bigr) =
\rho(q)$ with $\lambda=\frac{q-p}{1-p}$ for any $q\ge p$.
The opposite direction is also straightforward where one may simply discard the input state and prepare $\rho_a$ with an appropriate probability.
Thus, for a finite-dimensional system without locality constraints, the interpolation parameter $p$ can be changed freely by elementary quantum channels.

In this paper, we revisit linear interpolation from the perspective of \emph{locality} in many-body quantum systems.
We consider $n$ qudits arranged on a spatial lattice or, more generally, on a graph equipped with a notion of connectivity and locality.
Given two many-body states $\rho_a$ and $\rho_b$, we ask whether a finite-depth local quantum channel can transform $\rho(p)$ into $\rho(q)$ with $q\neq p$.
Here, local channels are implemented by finite-depth circuits of local quantum operations with initially uncorrelated ancillas, without access to globally shared randomness or instantaneous long-range classical communication.

\begin{figure}
\centering
{
\includegraphics[width=0.4\textwidth]{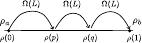}
}
\caption{A linear interpolation of many-body states $\rho_a$ and $\rho_b$. Changing the mixing parameter $p$ generally requires $\Omega(L)$-depth quantum channels where $L$ is the system size. 
}
\label{fig_illustration}
\end{figure}

Our central result is that, for a broad class of pairs $(\rho_a,\rho_b)$, the mixing parameter generally cannot be changed by any finite-depth local quantum channel.
In other words, the transformation
\begin{align}
\rho(p) \mapsto \rho(q), \qquad p,q\in(0,1),\quad p\neq q,
\end{align}
generally requires long-range quantum channels, as illustrated in Fig.~\ref{fig_illustration}.
Thus, an elementary operation that can be freely performed on a single qubit becomes highly constrained in a many-body setting.

\subsection{Representative examples}

Here we highlight several representative examples that illustrate different forms of such obstructions to linear interpolation. 

\subsubsection*{Product states}
The first example is particularly simple. 
Consider the linear interpolation between two product states:
\begin{align}
\rho_a = |0^n\rangle\langle0^n|, \qquad 
\rho_b = |1^n\rangle\langle1^n|.
\end{align}
Although neither state possesses long-range entanglement, transforming $\rho(p)$ into $\rho(q)$ for fixed $p,q\in(0,1)$ with $q\notin\{p,1-p\}$ requires long-range quantum channels.

The only exception to this obstruction is the following \emph{mirror path}, which exchanges $\rho_a$ and $\rho_b$:
\begin{align}
(1-p)\rho_a + p \rho_b \longrightarrow p\rho_a + (1-p) \rho_b.
\end{align}
This transformation can be implemented by the onsite unitary $X^{\otimes n}$, whereas all other changes of the mixing parameter are prohibited under shallow local quantum channels.

As the two endpoint states contain neither long-range entanglement nor long-range connected correlations, this result may initially appear counterintuitive.
The key observation is that the two states satisfy the following properties:
\begin{itemize}
\item \emph{Clustering:} Both $\rho_a$ and $\rho_b$ have decaying connected correlation functions.
\item \emph{Local distinguishability:} The two states can be distinguished by local observables at widely separated locations.
\end{itemize}
These two conditions imply that any non-mirror change of the mixing parameter requires a channel whose range grows as $\Omega(L)$, where $L$ is the linear size of the system, as summarized in theorem~\ref{thm:connected_correlation} in section~\ref{sec:connected}.

\subsubsection*{Product state and maximally mixed state}
Next, consider a linear interpolation between a pure state and a maximally mixed state:
\begin{align}
\rho(p) = (1-p)|0^n\rangle\langle0^n| + p\frac{I}{2^n}.
\label{eq:introduction-product-maxmixed}
\end{align}
Although the two endpoint states can be transformed into one another by depth-one local channels (depolarizing and reset), no constant-depth local channel can transform $\rho(p)$ into $\rho(q)$ for fixed $p,q\in(0,1)$ with $q\neq p$, with an error vanishing in the thermodynamic limit.
Crucially, this no-go result also rules out the mirror path $p\mapsto 1-p$.

The two endpoint states satisfy the clustering and local-distinguishability conditions discussed above.
The stronger constraint follows from two additional properties:
\begin{itemize}
\item \emph{Flat local spectrum:} The reduced product state $\rho_{a,R}$ is proportional to a projector.
\item \emph{Local support with vanishing overlap:} The support of $\rho_{a,R}$ is contained in that of $\rho_{b,R}$, and the latter contains $\rho_{a,R}$ with exponentially small weight $2^{-|R|}$.
\end{itemize}
These properties allow us to rule out the mirror transformation, as summarized in theorem~\ref{thm:support} in section~\ref{sec:spectrum}.

\subsubsection*{Toric code and noisy toric code}
The next example concerns a quantum error-correction setting.
Consider a toric code state $|\mathrm{TC}\rangle$, and its noisy version:
\begin{align}
\rho_a = |\mathrm{TC}\rangle\langle\mathrm{TC}|, \qquad
\rho_b = \mathcal N_{\mathrm{Pauli}}(\rho_a),
\end{align}
where $\mathcal N_{\mathrm{Pauli}}$ applies local Pauli noise at a fixed nonzero error rate.
Examples include the depolarizing channel and local $X$- or $Z$-dephasing channels.
Even though the endpoint transformation $\rho_a\to\rho_b$ can be implemented by a depth-one noise channel, no constant-depth local channel can transform $\rho(p)$ into $\rho(q)$ for $p,q\in(0,1)$ with $q\neq p$, with an error vanishing in the thermodynamic limit. 
These states satisfy the same flat-spectrum and local-support conditions discussed above, so the obstruction follows from the same theorem~\ref{thm:support}.

This obstruction is consistent with the familiar threshold-like behavior of topological order parameters under local noise or at finite temperature.
As the noise strength increases, quantities such as topological entanglement negativity can remain stable over a finite regime and then undergo a sharp drop, rather than varying smoothly between their clean and strongly mixed values~\cite{FanBaoAltmanVishwanath2024}.
Our result suggests that a gradual change of topological entanglement through linear interpolations cannot generally be realized by finite-depth local dynamics.
\footnote{ 
Similar discontinuous behavior of topological entropy has been studied at finite temperature~\cite{CastelnovoChamon,mazavc2012topological,li2019finite}.
However, changing temperature does not necessarily correspond to a finite-depth local quantum channel, as thermalization may require a time that grows with system size.
}

\subsubsection*{Distinct quantum phases}
The key characteristic of the two previous examples is that one state $\rho_b$ is a noisy version of the other $\rho_a$.
Another important class concerns the linear interpolation between two distinct quantum phases.
As a prototypical example, consider
\begin{align}
\rho(p) = (1-p)|\mathrm{TC}\rangle\langle\mathrm{TC}| + p|0^n\rangle\langle0^n|.
\label{eq:introduction-toric-product}
\end{align}
In this case, the local support of $\rho_b$ does not contain that of $\rho_a$, and thus Theorem~\ref{thm:support} does not apply.

A no-go result can instead be established by local operators that robustly distinguish phases.
Recall that two (possibly mixed) topological states belong to distinct phases when they cannot be connected in both directions by finite-depth quantum channels~\cite{CoserPerezGarcia}.
Recent work~\cite{LiLeeYoshida} established quantitative bounds of the form
\begin{align}
\sup_{\mathcal{E} \in \mathrm{finite-depth}}
\mathcal{F}\left(
\rho_{a,R},
\Tr_{R^c}(\mathcal{E}(\rho_b))
\right)
=
e^{-\Omega(|R|)}.
\end{align}
This suggests using a local witness to distinguish $\rho_a$ from $\rho_b$ even after shallow local deformations of $\rho_b$.

The key observation is that the obstruction can be established under the following properties:
\begin{itemize}
\item \emph{Clustering:}
The state $\rho_a$ has decaying two-point connected correlations.

\item \emph{Robust witness:}
There exists a local operator $W_R$ whose expectation value approaches one on $\rho_a$, but remains small on all sufficiently shallow local deformations of $\rho_b$.
\end{itemize}
For the toric-code example, the bound above suggests that the spectral projector of $\rho_{a,R}$ can serve as such a robust witness.
Under this condition, Theorem~\ref{thm:witness} in Section~\ref{sec:robust} implies that changing the mixing parameter requires $\Omega(L)$-depth quantum channels, including the mirror transformation $p\mapsto 1-p$.
The same argument applies more generally to other pure or mixed topological phases whenever such a robust witness exists.
Related obstructions for topological stabilizer states with distinct anyon data have been studied in Ref.~\cite{EllisonEtAlChirality}.

\subsubsection*{Spontaneously broken $\mathbb{Z}_2$ symmetry}
Another interesting application concerns the symmetric mixture representing a spontaneously broken $\mathbb{Z}_2$ phase,
\begin{align}
\rho_a
=
\frac{1}{2}
\left(
|0\rangle\langle 0|^{\otimes n}
+
|1\rangle\langle 1|^{\otimes n}
\right),
\end{align}
and the $\mathbb{Z}_2$-symmetric paramagnetic state
\begin{align}
\rho_b
=
|+\rangle\langle +|^{\otimes n}.
\end{align}
Their linear interpolation is
\begin{align}
\rho(p)
=
\frac{1-p}{2}
|0\rangle\langle 0|^{\otimes n}
+
\frac{1-p}{2}
|1\rangle\langle 1|^{\otimes n}
+
p
|+\rangle\langle +|^{\otimes n}.
\end{align}
This example is naturally motivated by the transverse-field Ising Hamiltonian
\begin{align}
H
=
-J_Z
\sum_j
Z_jZ_{j+1}
-
J_X
\sum_j
X_j.
\end{align}
In the limit $J_Z\gg J_X$, the states $|0\rangle^{\otimes n}$ and $|1\rangle^{\otimes n}$ are the two symmetry-broken ground states, while in the opposite limit $J_X\gg J_Z$, the ground state approaches the paramagnetic product state $|+\rangle^{\otimes n}$.

Unlike the preceding examples, the symmetric mixture $\rho_a$ has long-range connected correlations, and therefore does not itself satisfy the clustering assumption of previous arguments.

The key observation is that the interpolation can instead be viewed as a \emph{three-component} probability-updating problem. 
The three component states
\begin{align}
|0\rangle\langle 0|^{\otimes n},
\qquad
|1\rangle\langle 1|^{\otimes n},
\qquad
|+\rangle\langle +|^{\otimes n}
\end{align}
satisfy the following properties:
\begin{itemize}
\item \emph{Clustering:}
Each component state is a product state and hence has exact clustering.

\item \emph{Local distinguishability:}
The three component states can be distinguished on two mutually distant regions with errors that decrease exponentially with the region size.
\end{itemize}
These properties allow us to generalize the obstruction to mixtures with multiple components, as established in Theorem~\ref{thm:multiple-component} in Section~\ref{sec:multi-compoenent}.
In particular, for fixed $p,q\in(0,1)$ with $q\neq p$, changing $\rho(p)$ into $\rho(q)$ requires $\Omega(L)$-depth local quantum channels.

A closely related conclusion applies when the paramagnetic product state is replaced by the maximally mixed state $\rho_b = \frac{I}{2^n}$.
In that case, the interpolation connects the ordered ferromagnetic ensemble ($T=0$) to the infinite-temperature state ($T=\infty$) of the Ising model in two or higher dimensions:
\begin{align}
H = - J_Z \sum_{\langle i,j\rangle} Z_i Z_j.
\end{align}
The three component states remain locally distinguishable on sufficiently large regions, and changing their relative weights is again ruled out by finite-depth local dynamics.

\subsubsection*{General results}

The examples above illustrate how the obstruction to linear interpolation depends on the properties of the two endpoint states.
In all five examples, non-mirror transformations require $\Omega(L)$-depth local quantum channels.
The applicability of our results and the additional constraints on mirror transformations are summarized in the following table.

\begin{center}
\small
\renewcommand{\arraystretch}{1.3}
\begin{tabular}{|>{\raggedright\arraybackslash}p{1.25in}|>{\raggedright\arraybackslash}p{1.7in}|>{\raggedright\arraybackslash}p{1.7in}|>{\raggedright\arraybackslash}p{1.45in}|}
\hline
\textbf{Pair of states}
&
\textbf{Generic obstruction}
&
\textbf{Additional mechanism}
&
\textbf{Mirror path}
\\
\hline
$|0^n\rangle$, $|1^n\rangle$
&
Connected correlations (Thm.~\ref{thm:connected_correlation})
&
None
&
Depth one
\\
\hline
$|0^n\rangle$, $I/2^n$
&
Connected correlations (Thm.~\ref{thm:connected_correlation})
&
Local support (Thm.~\ref{thm:support})
&
No constant-depth channel
\\
\hline
TC, noisy TC
&
Connected correlations (Thm.~\ref{thm:connected_correlation})
&
Local support (Thm.~\ref{thm:support}, App.~\ref{app:noisy-toric})
&
No constant-depth channel
\\
\hline
TC, SRE state
&
Connected correlations (Thm.~\ref{thm:connected_correlation})
&
Robust witness (Thm.~\ref{thm:witness})
&
Requires $\Omega(L)$ depth
\\
\hline
$\mathbb Z_2$ SSB mixture, $|+^n\rangle$
&
Multiple-component obstruction (Thm.~\ref{thm:multiple-component})
&
Local decoding of three component states
&
Requires $\Omega(L)$ depth
\\
\hline
\end{tabular}
\end{center}

\subsection{Applications}

Our results have applications in a broad range of settings, from quantum many-body physics and quantum gravity to quantum information theory.

\subsubsection*{First-order phase transitions}

Our results provide a complementary perspective on the dynamical bottlenecks associated with first-order phase transitions.
Near a first-order transition, the equilibrium state can be approximated by a mixture of two competing phases,
\begin{align}\label{eq:naive-1st-order}
\widetilde\rho(\lambda)
\simeq
\bigl(1-p(\lambda)\bigr)\widetilde\rho_a(\lambda)
+
p(\lambda)\widetilde\rho_b(\lambda),
\end{align}
where $\lambda$ is an external control parameter and $p(\lambda)$ determines the relative weights of the two phases.
Following this coexistence path by local dynamics requires changing these weights.
If the two phases $\widetilde\rho_a(\lambda)$ and $\widetilde\rho_b(\lambda)$ themselves change little as $\lambda$ varies, the main effect is to change their relative weight $p(\lambda)$.
Our results then imply the time-accuracy tradeoff
\begin{align}
T
\gtrsim
\frac{L}{\eta},
\end{align}
for an evolution that follows the interpolation with trace-norm error $\eta$, provided that corrections from long-distance correlations are negligible compared with $\eta$.
Thus, accurately following the coexistence path adiabatically can require an extremely long time. 
In particular, exponentially small error would require exponentially long evolution.
This is in sharp contrast with a continuous transition with a polynomially closing finite-size gap, where, under suitable assumptions, the adiabatic path can typically be followed with exponentially small error in polynomial time~\cite{KatoAdiabatic, JansenRuskaiSeiler, LidarRezakhaniHamma, JorgEtAlEnergyGaps}.

Our result suggests why a physical first-order transition may follow a different route from the direct reweighting of the two phases in Eq.~\eqref{eq:naive-1st-order}.
In the usual physical picture, after the system is driven past coexistence, the new phase nucleates locally and its domains grow.
The intermediate states then contain spatially separated domains of both phases, rather than a global probabilistic mixture of two fixed states.

\subsubsection*{Quantum extremal surfaces}

Our results also provide a new perspective on an apparent puzzle concerning the quantum extremal surface (QES) formula in the AdS/CFT correspondence.
This formula gives the entropy of a boundary region $A$ as~\cite{RyuTakayanagi, EngelhardtWallQES}
\begin{align}
S(A)
=
\min_{\gamma\sim A}
\left[
\frac{\operatorname{Area}(\gamma)}{4G}
+
S_{\mathrm{bulk}}(b_\gamma)
\right].
\end{align}
Here, the minimum is taken over quantum extremal surfaces homologous to $A$, and $b_\gamma$ is the bulk region bounded by $A$ and $\gamma$.
Consider a linear mixture of two semiclassical bulk states,
\begin{align}
\rho_{\mathrm{bulk}}(p)=(1-p)\rho_0+p\rho_1.
\end{align}
A naive application of the QES prescription to this interpolated state can give an answer that is inconsistent with the linearity of the bulk-to-boundary map~\cite{AlmheiriDongSwingle}.
Akers and Penington showed that this apparent conflict is resolved by a refined gravitational replica calculation that properly accounts for subdominant saddles~\cite{AkersPeningtonLeading}. 

Our result provides a complementary but conceptually distinct interpretation.
The interpolated states are perfectly valid quantum states, and their entanglement entropies are correctly reproduced by the refined QES prescription, as pointed out by Akers and Penington.  
However, changing the mixing probability is generically prohibited under finite-depth local boundary dynamics.
Thus, while the interpolated family exists mathematically, motion along this family cannot be implemented by shallow local boundary evolution.
This suggests a complexity-based protection for the QES formula where the apparent conflict with the naive prescription may not arise along perturbations constrained by boundary locality.

\subsubsection*{Quantum error correction and logical channels}
The linear interpolation between $|0^n\rangle$ and $|1^n\rangle$ admits a
natural quantum-error-correction interpretation.
These two states are the logical codewords of the repetition code,
\begin{align}
|\widetilde 0\rangle
=
|0^n\rangle,
\qquad
|\widetilde 1\rangle
=
|1^n\rangle,
\end{align}
and
\begin{align}
\rho(p)
=
(1-p)
|\widetilde 0\rangle\langle\widetilde 0|
+
p
|\widetilde 1\rangle\langle\widetilde 1|
\end{align}
is a mixed state of the encoded logical qubit.
Changing $p$ then corresponds to a logical quantum channel that
reweights the two logical basis states.

Our results show that a generic transformation $\rho(p)\to\rho(q)$ with $p,q\in(0,1)$ cannot be implemented by a finite-depth local quantum channel on the physical qubits.
The obstruction to linear interpolation may therefore be viewed as a restriction on locality-preserving logical channels in exact or approximate quantum codes.
In this sense, our results are reminiscent of Eastin--Knill- and Bravyi--K\"onig-type restrictions on transversal and locality-preserving logical operations~\cite{EastinKnill, BravyiKoenig, PastawskiYoshida}, but apply here to logical quantum channels that change the probability distribution over encoded states.

\subsubsection*{Updating classical probability distributions}

The multiple-component obstruction also admits a purely classical interpretation. 
Consider a classical probability distribution
\begin{align}
\rho(\mathbf p)
=
\sum_{\alpha=1}^K
p_\alpha
|x_\alpha\rangle\langle x_\alpha|,
\end{align}
where the classical labels $x_\alpha$ can be decoded on sufficiently large but finite regions. 
A natural example is a probability distribution over classical codewords $\mathcal C=\{x_\alpha\}_{\alpha=1}^K\subseteq\{0,1\}^n$.
Each codeword state $|x_\alpha\rangle\langle x_\alpha|$ is a product state and therefore has exact clustering.
Many families of classical error-correcting codes admit local decoding on two distant regions. 
For instance, random codes with $K\ll 2^{|R|}$ codewords typically satisfy this assumption.
We ask whether a local process can update the probability distribution from $\mathbf p$ to another distribution $\mathbf q$. 
The multiple-component obstruction implies that a generic update requires a quantum channel of depth $\Omega(L)$, unless $\mathbf q$ is obtained from $\mathbf p$ by a permutation of the component labels.

This perspective has broader implications for learning and distribution updating.
Learning may be viewed as gradually modifying a probability distribution until it approaches a target distribution.
Our results suggest that following a linear interpolation between two distributions can require a long time when the allowed update rules are spatially local. 
Modern learning architectures, including large language models, evade these assumptions through nonlinear parameterizations, long-range communication mechanisms such as attention, and sequential autoregressive generation.

\subsubsection*{A continuous family of mixed-state phases}

The classification of quantum phases is a central problem in many-body physics, and its extension to mixed states has attracted considerable interest.
Our results have implications for the classification of mixed-state phases based on two-way connectivity by finite-depth local quantum channels~\cite{CoserPerezGarcia, SanZouHsieh}.
Under this definition, linear interpolation can yield a continuous family of distinct phases.
For example, the states $(1-p)|0^n\rangle\langle0^n|+p|1^n\rangle\langle1^n|$ belong to inequivalent phases for distinct $p\in(0,1/2)$.

Another example is the interpolation between a pure toric-code ground state and the maximally mixed state,
\begin{align}
\rho(p)=(1-p)|\mathrm{TC}\rangle\langle\mathrm{TC}|+p\frac{I}{2^n}.
\end{align}
Although independent depolarizing noise connects these endpoints by a depth-one local channel, preparing any nontrivial mixture in $p\in (0,1)$ from the pure toric-code state requires depth $\Omega(L)$.
Furthermore, distinct $p\in(0,1)$ label inequivalent mixed-state phases.
Thus, a continuous family of states can contain a continuous family of distinct phases, even when its endpoints are connected by shallow local dynamics.

\section{Obstructions to linear interpolations}

In this section, we present four theorems that underlie the examples discussed in the introduction.
We make the conditions explicit and sketch the proofs.

\subsection{Obstruction from connected correlations}
\label{sec:connected}

We begin with a general obstruction to linear interpolation based on connected correlation functions.
A representative example is the interpolation between a pure product state and the maximally mixed state:
\begin{align}
\rho(p) = (1-p)|0^n\rangle\langle0^n| + p\frac{I}{2^n}.
\end{align}
Although both endpoint states have vanishing connected correlations between distant regions, their linear interpolation exhibits long-range correlations arising from the shared mixing parameter $p$.
As we will show, these correlations constrain how the mixing parameter can change under local quantum channels.

Our first result relies on two assumptions.

\begin{definition}[Clustering of connected correlations]
A many-body state $\rho$ is said to have decaying $m$-point connected correlations if, for local observables $O_1,\cdots,O_m$ with $\|O_j\|\leq 1$ supported on mutually separated regions $R_1,\cdots,R_m$,
\begin{align}
\left|
\left\langle O_1\cdots O_m\right\rangle_c
\right|
\leq \epsilon_{\mathrm{cl}}(\ell),
\end{align}
where $\ell$ denotes the minimum separation between the regions $R_j$ and $\epsilon_{\mathrm{cl}}(\ell)\to 0$ as $\ell\to\infty$.
Here, $\langle O_1\cdots O_m\rangle_c$ denotes the connected $m$-point correlation function, whose precise definition is given in Appendix~\ref{app:connected}.
\end{definition}

This condition is satisfied by many physically relevant states, including short-range entangled states, gapped ground states with exponential clustering, and thermal states with a finite correlation length.
Haar-random states also satisfy this condition with overwhelming probability for observables supported on fixed-size regions.

\begin{definition}[Local distinguishability]
\label{def:local_distinguishability}
Two many-body states $\rho_a$ and $\rho_b$ are said to be locally distinguishable if there exists a positive constant $\Delta>0$, independent of the system size, and local observables $O_j$ with $\|O_j\|\leq 1$, supported on mutually distant regions $R_j$, such that
\begin{align}
\left|
\Tr\left[O_j(\rho_a-\rho_b)\right]
\right|
\geq \Delta
\end{align}
for each $j$.
\end{definition}

This condition requires that the two states can be distinguished by local measurements at several well-separated locations.

\begin{theorem}[Connected correlations]
\label{thm:connected_correlation}
Suppose that $\rho_a$ and $\rho_b$ have decaying connected correlations through fourth order and remain locally distinguishable on four mutually distant regions.
Then, for fixed $p,q\in(0,1)$ with $q\neq p,1-p$, any local quantum channel $\mathcal E$ satisfying
\begin{align}
\left\|
\mathcal E(\rho(p))-\rho(q)
\right\|_1
\leq \eta_0
\end{align}
requires $\Omega(L)$-depth.
Here, $\eta_0>0$ depends only on $p$, $q$, and the local distinguishability gap $\Delta$, and is independent of the system size $L$.
\end{theorem}

Thus, under rather general assumptions, a sublinear-depth local quantum channel cannot change the mixing parameter except for the possible mirror transformation $p\mapsto 1-p$.
The mirror transformation can indeed be realized by a depth-one channel in some cases, such as the interpolation between $|0^n\rangle$ and $|1^n\rangle$, where the two states are exchanged by $X^{\otimes n}$.

\subsubsection*{Proof idea}
The key observation is that, although connected correlations decay within each endpoint state, their linear interpolation generally exhibits long-range correlations arising from the shared mixing parameter $p$.
For local observables $O_1,\ldots,O_m$ supported on mutually distant regions, the connected correlators take the form
\begin{align}
C(O_1,\ldots,O_m;\rho(p))
=
\kappa_m(p)\prod_{i=1}^m d_i
+O(\epsilon_{\mathrm{cl}}),
\end{align}
where $d_i=\Tr[O_i(\rho_b-\rho_a)]$ and $\kappa_m(p)$ is the $m$-th cumulant of a Bernoulli distribution with probability $p$.

The essential intuition is that a shallow local quantum channel cannot generate the long-range correlations associated with changing the mixing probability.
This intuition can be made precise by examining second- and fourth-order connected correlators, which lead to the constraint
\begin{align}
p(1-p)=q(1-q),
\end{align}
up to small errors.
Thus, the only possibilities are $q=p$ and $q=1-p$, where the latter corresponds to exchanging the two components.

The argument also provides a quantitative version of the obstruction.
Let
\begin{align}
\eta
\equiv
\left\|
\mathcal E(\rho(p))-\rho(q)
\right\|_1.
\end{align}
If the clustering error is bounded by $\epsilon_{\mathrm{cl}}$, the mixing parameters satisfy
\begin{align}
|\theta_p(q)|
\leq
O\!\left(
\frac{\eta+\epsilon_{\mathrm{cl}}}{\Delta^4}
\right),
\label{eq:finite-error-theta}
\end{align}
where
\begin{align}
\theta_p(q)
\equiv
p(1-p)q(1-q)
\left[
p(1-p)-q(1-q)
\right].
\end{align}
Consequently, $q$ approaches either $p$ or $1-p$ as the errors vanish.

The proof is presented in Appendix~\ref{app:connected}.
An alternative derivation using second- and third-order connected correlators is also given there.
The latter requires clustering only through third order, but gives a weaker finite-error bound.

\subsection{Obstruction from local support}
\label{sec:spectrum}

We next consider a stronger obstruction based on the local spectral and support structures of $\rho_a$ and $\rho_b$.
Under additional assumptions, we show that the mirror transformation $p\mapsto 1-p$, which remains possible in Theorem~\ref{thm:connected_correlation}, is also ruled out by finite-depth local quantum channels.

A representative example is the interpolation between a pure product state and the maximally mixed state in Eq.~\eqref{eq:introduction-product-maxmixed}.
In this example, $\rho_b$ is locally more mixed than $\rho_a$.
More precisely, on a local region $R$, we have
\begin{align}
\rho_{a,R}=|0^R\rangle\langle0^R|,
\qquad
\rho_{b,R}=\frac{I_R}{2^{|R|}}.
\end{align}
The support of $\rho_{a,R}$ is contained in that of $\rho_{b,R}$, while the overlap between the two states decreases exponentially with $|R|$.
As we will show, similar properties hold for a toric-code state and its noisy version.

\begin{theorem}[Local support]
\label{thm:support}
Let $\rho_a$ and $\rho_b$ be two many-body states satisfying the following conditions on sufficiently large local regions $R$:
\begin{itemize}
\item \emph{Flat local spectrum:}
The reduced density matrix of $\rho_a$ has a flat nonzero spectrum,
\begin{align}
\rho_{a,R}
=
\frac{\Pi_{a,R}}{\Tr\Pi_{a,R}},
\end{align}
where $\Pi_{a,R}$ is its support projector.

\item \emph{Local support and vanishing overlap:}
The normalized local overlap
\begin{align}
\epsilon_{\mathrm{ov}}(R)
\equiv
\frac{\Tr(\rho_{a,R}\rho_{b,R})}
{\Tr(\rho_{a,R}^2)}
\end{align}
is strictly positive on every sufficiently large finite region, with a lower bound independent of the total system size, and satisfies
\begin{align}
\epsilon_{\mathrm{ov}}(R)\longrightarrow 0
\end{align}
as the region size increases.
Furthermore, the reduced states satisfy
\begin{align}
\rho_{b,R}
\geq
\epsilon_{\mathrm{ov}}(R)\rho_{a,R}.
\label{eq:local-component-condition}
\end{align}

\item \emph{Clustering:}
Both $\rho_a$ and $\rho_b$ have decaying two-point connected correlations.
\end{itemize}
Then, for fixed $p,q\in(0,1)$, if a finite-depth local quantum channel $\mathcal E$ satisfies
\begin{align}
\left\|
\mathcal E(\rho(p))-\rho(q)
\right\|_1=o(1),
\end{align}
we necessarily have
\begin{align}
q=p.
\end{align}
\end{theorem}

The local-support condition in Eq.~\eqref{eq:local-component-condition} is stronger than support inclusion and vanishing overlap alone.
More precisely, it requires that $\rho_{b,R}$ contains $\rho_{a,R}$ as a component with a weight given by their normalized local overlap.
For the product-state and maximally mixed-state example, this weight is exactly $2^{-|R|}$.

\subsubsection*{Proof idea}

The proof uses the local support projectors $X_R=\Pi_{a,R}$ as binary tests that distinguish the two endpoint states with vanishing error.
By considering two mutually distant regions, we show that a shallow local channel can only preserve or exchange the two components of the mixture, corresponding to $q=p$ or $q=1-p$, respectively.
This argument requires only two-point connected correlations.

To rule out the mirror transformation, we use the local-support condition.
On every finite region, $\rho_b$ contains a nonzero component of $\rho_a$, even though its weight decreases with the region size.
A finite-depth local channel preserves this property, since its action on a local region depends only on a finite neighborhood.
Consequently, it cannot transform $\rho_b$ into $\rho_a$ while simultaneously transforming $\rho_a$ into $\rho_b$.
The full proof is presented in Appendix~\ref{app:support-proof}.

\subsubsection*{Two-point correlation obstruction}
The first part of the proof also gives a useful refinement of Theorem~\ref{thm:connected_correlation}.
When the endpoint states can be distinguished with vanishing error by local binary measurements, two-point clustering alone is sufficient to rule out non-mirror transformations at sublinear depth.
This should be contrasted with Theorem~\ref{thm:connected_correlation}, which allows more general local distinguishability but requires connected correlations through third or fourth order.

\begin{corollary}[Two-point correlation obstruction]
\label{cor:two-point-obstruction}
Suppose that there exist local operators $0\leq X_R\leq I$ on two mutually distant regions such that
\begin{align}
\Tr(X_R\rho_a)=1-o(1),
\qquad
\Tr(X_R\rho_b)=o(1),
\end{align}
and that both $\rho_a$ and $\rho_b$ have decaying two-point connected correlations.
Then, for fixed $p,q\in(0,1)$ with $q\neq p,1-p$, any local quantum channel $\mathcal E$ satisfying
\begin{align}
\left\|
\mathcal E(\rho(p))-\rho(q)
\right\|_1\leq\eta_0
\end{align}
requires $\Omega(L)$-depth.
Here, $\eta_0>0$ depends only on $p$ and $q$, and is independent of the system size $L$.
\end{corollary}

The proof is presented in Appendix~\ref{app:two-point-proof}.

\subsubsection*{Noisy toric code}
The same structure appears for stabilizer states under probabilistic Pauli noise, where the weight is given by the probability of the trivial local syndrome and decreases exponentially with the volume of $R$.
In particular, for a toric-code state $\rho_a=|\mathrm{TC}\rangle\langle\mathrm{TC}|$ and its noisy version $\rho_b=\mathcal N_{\mathrm{Pauli}}(\rho_a)$, Theorem~\ref{thm:support} implies that
\begin{align}
\mathcal E\big((1-p)\rho_a+p\rho_b\big)
\simeq
(1-q)\rho_a+q\rho_b
\quad\Longrightarrow\quad
q=p
\end{align}
for any finite-depth local quantum channel $\mathcal E$ with vanishing approximation error.
We provide the details in Appendix~\ref{app:noisy-toric}.

\subsubsection*{Limitation of the local-support obstruction}
One limitation of this theorem should be emphasized.
Unlike the connected-correlation obstruction, which requires $\Omega(L)$-depth for every non-mirror transformation, the local-support argument rules out the mirror transformation only at fixed depth.

In fact, this limitation is not merely an artifact of the proof.
For the interpolation between a product state and the maximally mixed state, one can construct a channel acting independently on blocks of $r$ qubits such that
\begin{align}
\left\|
\Phi_r^{\otimes L/r}(\rho(p))
-
\rho(1-p)
\right\|_1
\lesssim
\frac{L}{r}2^{-r}.
\end{align}
Choosing $r=C\log_2 L$ with $C>1$ gives a polynomially vanishing error.
Thus, a logarithmically growing channel range already suffices to approximately implement the mirror transformation.
The construction is presented in Appendix~\ref{app:mirror_map}.

In the next section, we introduce a stronger condition that rules out the mirror transformation even for sublinear-depth channels, establishing an $\Omega(L)$ depth lower bound.

\subsection{Obstruction from robust witnesses}
\label{sec:robust}

The previous argument relies on the local-support condition and is therefore not directly applicable when $\rho_a$ and $\rho_b$ belong to distinct quantum phases.
A representative example is the interpolation between a toric-code state and a product state:
\begin{align}
\rho(p) = (1-p)|\mathrm{TC}\rangle\langle\mathrm{TC}| + p|0^n\rangle\langle0^n|.
\label{eq:introduction-toric-product}
\end{align}
We now present a complementary argument that does not rely on the flat-spectrum assumption.
Instead, it requires the existence of a local witness that remains robust under local deformations of one state.

\begin{definition}[Robust witness]
Let $W_R$ be an operator supported on a connected region $R$ satisfying $0\leq W_R\leq I$.
We say that $W_R$ is a depth-$r$ robust witness distinguishing $\rho_a$ from $\rho_b$ if
\begin{align}
\Tr(W_R\rho_a)\geq 1-\epsilon_{\mathrm{wit}}(R),
\end{align}
while, for every depth-$r$ local quantum channel $\Phi$,
\begin{align}
\Tr\left[W_R\Phi(\rho_b)\right]\leq\epsilon_{\mathrm{wit}}(R),
\end{align}
where $\epsilon_{\mathrm{wit}}(R)\to0$ as the size of $R$ increases.
\end{definition}

This condition requires that $W_R$ distinguish $\rho_a$ not only from $\rho_b$, but also from all local deformations of $\rho_b$ within the allowed depth.

\begin{theorem}[Robust witness]
\label{thm:witness}
Suppose that for every $\epsilon>0$ there is a constant $c>0$ such that, for regions $R$ of linear size $\Theta(L)$, there exists a depth-$cL$ robust witness $W_R$ with $\epsilon_{\mathrm{wit}}(R)\leq\epsilon$.
If $\rho_a$ has decaying two-point connected correlations, then any local quantum channel $\mathcal E$ satisfying
\begin{align}
\left\|\mathcal E(\rho(p))-\rho(q)\right\|_1\leq\eta_0
\end{align}
for fixed $p,q\in(0,1)$ with $p\neq q$ requires depth $\Omega(L)$.
Here, $\eta_0>0$ depends only on $p$ and $q$.
\end{theorem}

A crucial distinction from Theorem~\ref{thm:support} is that this theorem establishes an $\Omega(L)$-depth obstruction for the mirror path as well.
In particular, it applies to mixtures of distinct quantum phases whenever the required robust witness exists.

\subsubsection*{Proof idea}

Consider two mutually distant regions $R_1,R_2$ with robust witnesses $W_1,W_2$.
In the target mixture $\rho(q)$, local witnesses $W_1, W_2$, as well as their product $W_1W_2$, have expectation value approximately $1-q$.
The robust-witness condition ensures that the contribution from $\mathcal E(\rho_b)$ is negligible.
Thus, these expectation values must arise almost entirely from $\mathcal E(\rho_a)$.
However, since $\rho_a$ has decaying two-point correlations, the outcomes of the two distant witnesses must be approximately independent after a shallow local channel.
Combining these observations gives
\begin{align}
|(1-q)(q-p)|
\leq O\!\left(\epsilon_{\mathrm{wit}}(R)+\epsilon_{\mathrm{cl}}(\ell)+\eta\right),
\end{align}
where $\eta=\|\mathcal E(\rho(p))-\rho(q)\|_1$.
For fixed $p\neq q$, the right-hand side can be made sufficiently small for channels of depth at most $cL$, giving the claimed lower bound.
The full proof is presented in Appendix~\ref{app:witness-proof}.

\subsection{Multiple-component mixtures}
\label{sec:multi-compoenent}

The linear interpolation problem admits a natural generalization from two
states to a finite collection of many-body states. Consider
\begin{align}
\rho(\mathbf p)
=
\sum_{\alpha=1}^K
p_\alpha\rho_\alpha,
\qquad
\sum_{\alpha=1}^K p_\alpha=1,
\end{align}
where $\mathbf p=(p_1,\ldots,p_K)$ is a probability distribution over the component states. 
We ask whether a finite-depth local quantum channel can change the probability distribution from $\mathbf p$ to another distribution $\mathbf q$, while keeping the same set of component states.

In this section, we generalize the two-component obstruction to the $K$-component case. 

\begin{theorem}[Multiple-component obstruction]
\label{thm:multiple-component}
Let $K$ be fixed, and consider a collection of states $\{\rho_\alpha\}_{\alpha=1}^K$. 
Suppose that, on each of two mutually distant regions $R_1$ and $R_2$ separated by a distance $\Theta(L)$, there exists a $K$-outcome local measurement
\begin{align}
\left\{
X_\beta^{(i)}
\right\}_{\beta=1}^K,
\qquad
\sum_{\beta=1}^K
X_\beta^{(i)}
=
I,
\qquad
i=1,2,
\end{align}
that asymptotically distinguishes the component states with decoding error $\epsilon_{\mathrm{dec}}\rightarrow 0$:
\begin{align}
\Tr\!\left[
X_\alpha^{(i)}\rho_\alpha
\right]
\geq 
 1- \epsilon_{\mathrm{dec}}.
\label{eq:multiple-component-decoder}
\end{align}
Assume that every $\rho_\alpha$ has decaying two-point connected
correlations with clustering error $\epsilon_{\mathrm{cl}}\rightarrow 0$.

Let $\mathbf p$ and $\mathbf q$ be fixed probability distributions with $p_{\alpha},q_{\alpha}\not=0$ for $\alpha=1,\cdots,K$.
If a local quantum channel $\mathcal E$ satisfies
\begin{align}
\left\|
\mathcal E\bigl(\rho(\mathbf p)\bigr)
-
\rho(\mathbf q)
\right\|_1
\leq
\eta,
\end{align}
while the backward light cones of $R_1$ and $R_2$ remain mutually
distant, define the combined error scale
\begin{align}
\delta_K
\equiv
\eta
+
\epsilon_{\mathrm{dec}}
+
\epsilon_{\mathrm{cl}}.
\label{eq:multiple-component-delta}
\end{align}
Here, $K$ is held fixed, and the constants implicit in the error
bounds may depend on $K$.
Then, there exists a permutation matrix $P$ such that
\begin{align}
\left\|
\mathbf q-P\mathbf p
\right\|_1
=
O(\delta_K).
\label{eq:multiple-component-permutation-bound}
\end{align}
Consequently, if $\mathbf q$ is not a permutation of $\mathbf p$, there is a constant $\eta_0>0$, depending on $\mathbf p$, $\mathbf q$, and $K$ but not on $L$, such that any channel with $\eta\leq\eta_0$ requires depth $\Omega(L)$.
\end{theorem}

This theorem is a direct generalization of Corollary~\ref{cor:two-point-obstruction} where the local measurement $X^{(i)}_{\beta}$ reduces to a binary distinguisher.
This result applies quite generally to probability distributions over component states which can be distinguished with vanishing error on local regions.

\subsubsection*{Proof idea}

Consider the two local measurements $\{X_\beta^{(1)}\}$ and $\{X_\beta^{(2)}\}$ introduced above, which identify the component label on two distant regions $R_1$ and $R_2$.
In the target mixture $\rho(\mathbf q)$, these measurements return the same label $\beta$ on $R_1$ and $R_2$ with probability approaching one.
Since $\mathcal E(\rho(\mathbf p))$ is close to $\rho(\mathbf q)$, the probability of obtaining different labels on $\mathcal E(\rho(\mathbf p))$ must be small.
By linearity, this probability can be expressed as a weighted average of the disagreement probabilities on the individual states $\mathcal E(\rho_\alpha)$.
This implies that the two measurements $\{X_\beta^{(1)}\}$ and $\{X_\beta^{(2)}\}$ must also agree with probability approaching one on each $\mathcal E(\rho_\alpha)$.

However, a shallow local channel cannot generate long-range correlations within each component $\rho_\alpha$.
Thus, the outcomes of the measurements $\{X_\beta^{(1)}\}$ on $R_1$ and $\{X_\beta^{(2)}\}$ on $R_2$ are approximately independent in the state $\mathcal E(\rho_\alpha)$.
Their perfect agreement therefore implies that each input component $\rho_\alpha$ produces a definite output label in the state $\mathcal E(\rho_\alpha)$.
Since the target mixture contains all $K$ labels, the resulting assignment of output labels is a permutation of the input labels. 
The full proof, including the finite-error bound, is presented in Appendix~\ref{app:multiple-component-proof}.

\subsubsection*{How large can $K$ be?}
In Theorem~\ref{thm:multiple-component}, the number of component states $K$ was assumed to be fixed.
A natural question is how rapidly $K$ may grow with the system size while the obstruction continues to hold.
For approximately uniform probability distributions, the sufficient conditions obtained in Appendix~\ref{app:multiple-component-proof} become
\begin{align}
K\eta
+
K\epsilon_{\mathrm{dec}}
+
K^2\epsilon_{\mathrm{cl}}
\ll
1.
\label{eq:many-component-growing-K-condition-main}
\end{align}
Hence, we obtain
\begin{align}
K \ll \frac{1}{\eta},\  \frac{1}{\epsilon_{\mathrm{dec}}} ,\  \frac{1}{\sqrt{\epsilon_{\mathrm{cl}}}}.
\end{align}

There is also a fundamental limit from the local Hilbert space dimensions.
A region $R$ with Hilbert-space dimension $d^{|R|}$ cannot reliably distinguish more than approximately $d^{|R|}$ labels.
A local decoder for $K$ components therefore requires
\begin{align}
|R|
\gtrsim
\log_d K.
\end{align}

These bounds determine the regime in which the obstruction to linear interpolation applies.
Equivalently, their contrapositive provides a necessary condition for avoiding the obstruction.
Namely, if a family of probability distributions can be linearly interpolated efficiently by a finite-depth local quantum channel, then the number of component states $K$ must grow sufficiently rapidly with the system size.
This suggests that physically realizable interpolation processes are likely to involve a large number of components rather than a small fixed mixture.

This observation is also relevant to first-order phase transitions which will be further discussed below in section~\ref{sec:first-order-transition}.
Namely, while equilibrium may be described by a few competing saddles, local dynamics generally requires exploring a much larger set of intermediate configurations rather than simply changing their relative weights.

\section{Applications}\label{sec:applications}

We now discuss several physical interpretations and applications of the preceding results. 
The arguments in this section are intended to illustrate how the interpolation obstructions constrain familiar many-body scenarios, rather than to provide fully universal theorems in each setting.

\subsection{First-order phase transitions}
\label{sec:first-order-transition}

Continuous and first-order phase transitions have very different dynamical behaviors~\cite{LaumannMoessnerScardicchioSondhi}.
In many models, adiabatic evolution across a continuous transition requires a time polynomial in the system size, whereas a first-order transition requires an exponentially long time~\cite{KatoAdiabatic,JansenRuskaiSeiler,LidarRezakhaniHamma}.
This distinction is commonly attributed to the finite-size energy gap, which typically closes polynomially at continuous transitions but can become exponentially small at first-order transitions.

Here, we discuss a complementary explanation for the long time scales associated with first-order transitions that does not directly rely on a gap estimate.
The basic idea is that, near a first-order transition, the equilibrium state can be approximated by a probabilistic mixture of two competing phases.
Changing the control parameter changes their relative weights.
Our obstruction to linear interpolation then suggests that following this coexistence path by local dynamics can itself require a long time.
Below, we make this intuition more quantitative.

\subsubsection*{Trade-off along a linear interpolation}

Let us first consider an idealized path
\begin{align}
\rho(p)=(1-p)\rho_a+p\rho_b,
\qquad 0\leq p\leq1,
\end{align}
where $\rho_a$ and $\rho_b$ satisfy the assumptions of Theorem~\ref{thm:connected_correlation}.
Suppose that $\sigma(t)$ is generated by a geometrically local evolution with Lieb-Robinson velocity $v_{\mathrm{LR}}$, and remains close to the interpolation path,
\begin{align}
\left\|
\sigma(t)-\rho\bigl(p(t)\bigr)
\right\|_1
\leq\eta,
\label{eq:first-order-tracking-error}
\end{align}
throughout the evolution.

Consider an interval of $p$ contained inside either $(0,1/2)$ or $(1/2,1)$.
The finite-error version of Theorem~\ref{thm:connected_correlation} implies that, over times $t\lesssim L/v_{\mathrm{LR}}$, the mixing parameter can change by at most
\begin{align}
|\delta p|
\lesssim
\eta+\epsilon_{\mathrm{cl}}(cL),
\label{eq:first-order-local-change}
\end{align}
where $\epsilon_{\mathrm{cl}}(cL)$ measures the residual correlations between distant regions, and $c>0$ is a sufficiently small constant.
To traverse an $O(1)$ interval of the mixing parameter, the total evolution time must therefore satisfy
\begin{align}
T
\gtrsim
\frac{L}{
v_{\mathrm{LR}}
\left[\eta+\epsilon_{\mathrm{cl}}(cL)\right]
}.
\label{eq:first-order-time-accuracy}
\end{align}
When the clustering error is negligible compared with $\eta$, this gives $T\gtrsim L/(v_{\mathrm{LR}}\eta)$.
In particular, achieving exponentially small approximation error requires exponentially long evolution along such a linear interpolation.

\subsubsection*{Two-saddle description of a first-order transition}

\begin{figure}
\centering
\includegraphics[width=0.6\textwidth]{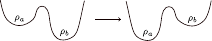}
\caption{A schematic picture of a first-order phase transition where two saddles switch as an external parameter changes.}
\label{fig_saddle}
\end{figure}

Many instances of thermal and quantum phase transitions can be described in terms of competing saddle-point contributions (Fig.~\ref{fig_saddle}).
Near a first-order transition, the equilibrium partition function may be approximated by
\begin{align}
Z(\lambda)
=
Z_a(\lambda)+Z_b(\lambda)+Z_{\mathrm{sub}}(\lambda),
\end{align}
where $Z_{\mathrm{sub}}$ contains subleading saddle configurations.
After normalization, the equilibrium state is approximately given by
\begin{align}
\widetilde\rho(\lambda)
\simeq
\bigl(1-p(\lambda)\bigr)\widetilde\rho_a(\lambda)
+
p(\lambda)\widetilde\rho_b(\lambda),
\label{eq:first-order-two-saddle}
\end{align}
where
\begin{align}
p(\lambda)
=
\frac{Z_b(\lambda)}
{Z_a(\lambda)+Z_b(\lambda)}.
\end{align}
As $\lambda$ changes throughout the transition, the relative weights of the two phases are exchanged, with $p(\lambda)$ changing from $0$ to $1$.

For simplicity, let us first assume that the two saddle states depend only weakly on $\lambda$, so that
\begin{align}
\widetilde\rho_a(\lambda)\simeq\rho_a,
\qquad
\widetilde\rho_b(\lambda)\simeq\rho_b.
\end{align}
The equilibrium path is then approximated by a linear interpolation between two fixed many-body states, and the preceding time--accuracy bound applies to local dynamics that remains close to this path.

More generally, the two saddle states $\widetilde\rho_a(\lambda)$ and $\widetilde\rho_b(\lambda)$ may themselves depend on $\lambda$.
Since each state remains within the same phase as $\lambda$ varies, we expect that $\widetilde\rho_\alpha(\lambda)$ and $\widetilde\rho_\alpha(\lambda')$ can be connected by shallow or quasi-local quantum channels, such as local circuits of logarithmic depth.
Thus, the variation of the individual saddle states does not necessarily require long-range dynamics.

Now, consider a local evolution implementing
\begin{align}
&(1-p)\widetilde\rho_a(\lambda)
+p\widetilde\rho_b(\lambda)
\nonumber\\
&\qquad\longrightarrow
(1-q)\widetilde\rho_a(\lambda')
+q\widetilde\rho_b(\lambda').
\end{align}
As discussed above, the saddle states within each phase are connected by shallow or quasi-local quantum channels, so their correlations remain negligible at large separations.
Importantly, the connected-correlation argument does not require $\widetilde\rho_a(\lambda)$ and $\widetilde\rho_a(\lambda')$, or $\widetilde\rho_b(\lambda)$ and $\widetilde\rho_b(\lambda')$, to be identical.
Since the two saddle states remain in their respective distinct phases as $\lambda$ varies, their clustering and local-distinguishability properties are preserved.
The connected-correlation argument therefore continues to apply, giving
\begin{align}
p(1-p)\simeq q(1-q),
\end{align}
for shallow local channels.
Consequently, the preceding time-accuracy bound extends to the case where the saddle states themselves vary with $\lambda$.

Our obstruction theorem suggests that a transition driven by local dynamics cannot generally proceed by simply changing the relative weights of two fixed macroscopic states.
Instead, local dynamics may proceed through nucleation, interface formation, and the growth of domains~\cite{BinderFirstOrder}.
The intermediate states then involve many different spatial configurations, rather than a global probabilistic mixture of two fixed states.
This picture is also consistent with our multiple-component obstruction in Section~\ref{sec:multi-compoenent}.
Thus, the equilibrium two-saddle description and the actual evolution under local dynamics can be very different.

\subsection{Linearity and quantum extremal surfaces}
\label{sec:qes-linearity}

Our obstruction to linear interpolation provides a new perspective on an apparent puzzle concerning the quantum extremal surface (QES) formula.
The AdS/CFT correspondence relates a theory of quantum gravity in an asymptotically anti-de Sitter bulk spacetime to a quantum many-body system living on its boundary. 
One of its central results is the quantum extremal surface formula where the entanglement entropy of a boundary region $A$ is given by~\cite{RyuTakayanagi, EngelhardtWallQES}
\begin{align}
S(A)
=
\min_{\gamma\sim A}
\left[
\frac{\operatorname{Area}(\gamma)}{4G}
+
S_{\mathrm{bulk}}(b_\gamma)
\right].
\label{eq:qes-formula}
\end{align}
Here $\gamma$ is a bulk codimension-two surface homologous to $A$, and $b_\gamma$ denotes the bulk region bounded by $A$ and $\gamma$. 
This formula generalizes the Ryu-Takayanagi (RT) prescription by including the entanglement entropy of quantum matter in the bulk region $b_\gamma$, in addition to the geometric area term.

\subsubsection*{Linearity puzzle}

\begin{figure}
\centering
{
\includegraphics[width=0.35\textwidth]{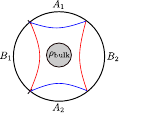}
}
\caption{A potential leading order violation of the QES formula in the AdS/CFT correspondence.
}
\label{fig_reconstruction}
\end{figure}

The quantum extremal surface formula has passed many nontrivial checks and provides a remarkably successful description of holographic entanglement entropy. 
Nevertheless, its naive application requires some care when the bulk state is a mixture of semiclassically distinct states. 
Akers and Penington exhibited a direct conflict between a naive application of the QES formula and the leading-order linearity of the entropy of such a mixture~\cite{AkersPeningtonLeading}.
Consider a boundary circle divided into four alternating regions as in Fig.~\ref{fig_reconstruction}:
\begin{align}
A_1,\quad B_1,\quad A_2,\quad B_2,
\end{align}
in cyclic order, and define
\begin{align}
A = A_1\cup A_2,
\qquad
B = B_1\cup B_2.
\end{align}
Here, we choose the sizes of the regions so that there are two competing extremal surfaces $\gamma_A$ and $\gamma_B$ that satisfy
\begin{align}
\mathcal A_A < \mathcal A_B,\qquad
\mathcal A_A
=
\operatorname{Area}(\gamma_A),
\quad
\mathcal A_B
=
\operatorname{Area}(\gamma_B).
\end{align}

Let us evaluate the entropy $S_{B}$ of the region $B$ using the QES formula.
Without the matter fields, $\gamma_A$ corresponds to the minimal surface. 
However, the two surfaces $\gamma_A$ and  $\gamma_B$  bound an intermediate bulk region that may contain a leading order entropy contribution.
Namely, consider two bulk states with the same approximate semiclassical geometry. 
In the first state $\rho_0$, the matter is pure and has negligible bulk entropy. 
We then have
\begin{align}
S_B(\rho_0)
&=
\min \left\{ 
\frac{\mathcal A_A}{4G}, \frac{\mathcal A_B}{4G}
\right\} = \frac{\mathcal A_A}{4G}.
\end{align}
In the second state $\rho_1$, the matter is highly mixed, with entropy $S_{\mathrm{mix}}$ large enough to change the preferred QES:
\begin{align}
S_B(\rho_1)
&=
\min \left\{ 
\frac{\mathcal A_A}{4G}+ S_{\mathrm{mix}}, \frac{\mathcal A_B}{4G} 
\right\} =  \frac{\mathcal A_B}{4G}
\end{align}
provided that 
\begin{align}
\frac{\mathcal A_B}{4G} - \frac{\mathcal A_A}{4G} < S_{\mathrm{mix}}.
\end{align}
Here, for simplicity of discussion, we will assume that the mixed component has a flat spectrum on a large subspace. 

Now consider the mixture
\begin{align}
\rho_{\mathrm{bulk}}(p)
=
(1-p)\rho_0 + p\rho_1.
\label{eq:qes-bulk-mixture}
\end{align}
A direct calculation shows that, at the leading order, we have 
\begin{align}
S( \rho_{\mathrm{bulk}}(p) )  = p S_{\mathrm{mix}}.
\end{align}
A na\"{i}ve evaluation of the QES formula, namely Eq.~\eqref{eq:qes-formula}, then gives
\begin{align}
S_B^{\mathrm{naive}}(p)
=
\min
\left\{
\frac{\mathcal A_A}{4G}
+
pS_{\mathrm{mix}},
\,
\frac{\mathcal A_B}{4G}
\right\}.
\label{eq:qes-naive-mixture}
\end{align}
This answer is linear in $p$ before undergoing a sharp QES transition when the two generalized entropies cross, after which it saturates at $\frac{\mathcal A_B}{4G}$.

This result is, however, at odds with the linearity of the boundary entanglement entropy. 
Let $\rho_0^{\mathrm{bdry}}$ and $\rho_1^{\mathrm{bdry}}$ be the corresponding boundary quantum states when the bulk states are $\rho_0$ and $\rho_1$ respectively. 
We now consider the boundary dual of $\rho_{\mathrm{bulk}}(p)
=
(1-p)\rho_0 + p\rho_1$. 
Since the bulk-to-boundary map is a quantum channel, the corresponding boundary state is linear in $p$ and is given by
\begin{align}
\rho^{\mathrm{bdry}}(p) = (1-p)\rho_0^{\mathrm{bdry}} + p \rho_1^{\mathrm{bdry}}.
\end{align}
Let us now directly evaluate the entropy of $\rho^{\mathrm{bdry}}(p)$ in the region $B$. 
For a linear interpolation $\rho^{\mathrm{bdry}}(p)$, it is useful to recall the following bounds:
\begin{align}
(1-p)S_B(\rho_0^{\mathrm{bdry}})
+
pS_B(\rho_1^{\mathrm{bdry}})
\leq
S_B(\rho^{\mathrm{bdry}}(p))
\leq
(1-p)S_B(\rho_0^{\mathrm{bdry}})
+
pS_B(\rho_1^{\mathrm{bdry}})
+
H_2(p),
\label{eq:boundary-mixture-entropy}
\end{align}
where $H_2(p)$ is the binary entropy. 
Since $H_2(p)=O(1)$, this requires
\begin{align}
S_B(\rho^{\mathrm{bdry}}(p))
=
(1-p)\frac{\mathcal A_A}{4G}
+
p\frac{\mathcal A_B}{4G}
+
O(1).
\label{eq:qes-linear-mixture}
\end{align}
The answers in Eqs.~\eqref{eq:qes-naive-mixture} and \eqref{eq:qes-linear-mixture} can differ at the leading order $1/G$. 
Thus, a na\"{i}ve minimization over QES saddles can violate the leading-order entropy bounds which must be obeyed by the boundary states.

\subsubsection*{Complexity protection for the QES formula}

Akers and Penington proposed a resolution to this conflict by evaluating the competing gravitational replica saddles. 
Namely, they found that a nominally subdominant saddle cannot be neglected in this regime. 
Including this subdominant contribution in the gravitational path integral modifies the na\'{i}ve answer and reproduces Eq.~\eqref{eq:qes-linear-mixture}, as required by the linearity of the boundary entropy.

Our results provide a complementary perspective on this conflict.
Observe that the mixture in Eq.~\eqref{eq:qes-bulk-mixture} is fundamentally akin to the linear interpolation between a product state and a maximally mixed state.
The important lesson from our theorems is that, while such linearly interpolated states are valid quantum mechanical states, changing the mixing probability cannot generally be realized by finite-depth local quantum channels.
If the corresponding boundary states satisfy the assumptions of our theorems, a similar obstruction would apply to the boundary interpolation.
This suggests that the statistical mixtures responsible for the apparent conflict with the naive QES formula may not be dynamically accessible through simple local boundary evolution.

This interpretation does not replace the refined QES prescription, which remains necessary for arbitrary statistical mixtures.
Rather, our results suggest that the failure of the naive prescription may be closely related to the nonlocal character of the corresponding interpolation in many-body state space.
It would be interesting to understand whether the required locality obstruction can be established directly for the holographic example.

\subsection{Logical channels in quantum error-correcting codes}

The linear interpolation between $|0^n\rangle$ and $|1^n\rangle$ admits a natural quantum-error-correction interpretation.
These two states span the code space of the repetition code,
\begin{align}
|\widetilde{0}\rangle=|0^n\rangle,
\qquad
|\widetilde{1}\rangle=|1^n\rangle,
\end{align}
and
\begin{align}
\rho(p)
=
(1-p)|\widetilde{0}\rangle\langle\widetilde{0}|
+
p|\widetilde{1}\rangle\langle\widetilde{1}|
\end{align}
may be viewed as a mixed state of the encoded logical qubit.
The logical Pauli operators can be represented as
\begin{align}
\widetilde{Z}=Z_i,
\qquad
\widetilde{X}=X^{\otimes n},
\end{align}
and both can be implemented at depth one.

In this interpretation, changing $p$ corresponds to implementing a logical quantum channel.
For example, consider the logical channel with Kraus operators
\begin{align}
K_0
&=
|\widetilde{1}\rangle\langle\widetilde{1}|
+
\sqrt{1-\lambda}\,
|\widetilde{0}\rangle\langle\widetilde{0}|,
\\
K_1
&=
\sqrt{\lambda}\,
|\widetilde{1}\rangle\langle\widetilde{0}|.
\end{align}
On the encoded mixture, this channel acts as
\begin{align}
\rho(p)
\longmapsto
\rho\bigl(p+\lambda(1-p)\bigr),
\end{align}
transferring probability from the logical state $|\widetilde{0}\rangle$ to $|\widetilde{1}\rangle$.

The key question is whether such a logical channel can be implemented by a finite-depth local quantum channel acting on the physical qubits.
Our results show that a transformation
\begin{align}
\rho(p)\longrightarrow\rho(q),
\qquad p,q\in(0,1),
\end{align}
requires depth $\Omega(L)$ for $q\neq p,1-p$.
The mirror transformation $p\mapsto1-p$ is implemented by the depth-one transversal logical operator $\widetilde{X}=X^{\otimes n}$.
A local replacement channel can also erase the encoded information and map every input to one of the endpoints, $p=0$ or $p=1$.

The linear-interpolation problem may therefore be viewed as a classification problem for locality-preserving logical quantum channels.
This perspective extends beyond the repetition code.
Consider instead the two product states
\begin{align}
|0^n\rangle,
\qquad
|\psi(\theta)^n\rangle,
\end{align}
where
\begin{align}
|\psi(\theta)\rangle
=
\cos\theta\,|0\rangle
+
\sin\theta\,|1\rangle
\end{align}
for a fixed small angle $\theta>0$.
These states satisfy the assumptions of Theorem~\ref{thm:connected_correlation}, since they can be distinguished on a sufficiently large but system-size-independent region.
Consequently, changing the interpolation parameter is ruled out by shallow local channels, apart from the possible mirror transformation.

This example also admits an approximate quantum-error-correction interpretation.
The overlap between the two product states vanishes exponentially,
\begin{align}
\left|
\langle 0^n|\psi(\theta)^n\rangle
\right|^2
=
\cos^{2n}\theta
\longrightarrow 0,
\end{align}
so they may be regarded as approximate logical codewords.
In particular, on a sufficiently large finite region $R$, the operator
\begin{align}
\widetilde Z_R
=
|0^R\rangle\langle 0^R|
-
|\psi(\theta)^R\rangle\langle\psi(\theta)^R|
\end{align}
acts as an approximate logical $Z$ operator, with errors controlled by the local overlap.

The logical exchange operation is also locality preserving.
Consider the single-qubit reflection
\begin{align}
U_\theta
=
\begin{pmatrix}
\cos\theta & \sin\theta \\
\sin\theta & -\cos\theta
\end{pmatrix}.
\end{align}
It satisfies $U_\theta^2=I$ and
\begin{align}
U_\theta|0\rangle
=
|\psi(\theta)\rangle,
\qquad
U_\theta|\psi(\theta)\rangle
=
|0\rangle.
\end{align}
Thus, the mirror transformation $p\mapsto1-p$ is implemented by the depth-one transversal circuit $U_\theta^{\otimes n}$.

\subsection{Updating classical probability distributions}

The multiple-component obstruction has a purely classical interpretation. 
Let $x_\alpha$ be many-body classical configurations and consider
\begin{align}
\rho(\mathbf p)
=
\sum_{\alpha=1}^K
p_\alpha
|x_\alpha\rangle\langle x_\alpha|.
\end{align}
If classical labels can be decoded on local regions, a shallow local stochastic circuit cannot implement a generic update
\begin{align}
\mathbf p
\longrightarrow
\mathbf q.
\end{align}

Given a current probability vector $\mathbf p$ and a target vector $\mathbf p'$, the most direct update path is the linear interpolation
\begin{align}
\mathbf p(s)
=
(1-s)\mathbf p+s\mathbf p',
\qquad
0\leq s\leq1.
\end{align}
For fixed $K$, or for $K$ within the regime discussed above, the same argument used for the binary interpolation implies
\begin{align}
T
\gtrsim
\frac{L}{\eta}
\end{align}
for a geometrically local process that follows this path with error $\eta$. 
Thus, following the linear update with exponentially small error may require an exponentially long time.

\subsubsection*{Perspective on large language models}

At first sight, our result may appear surprising, since modern learning systems such as large language models can efficiently represent highly complicated probability distributions.
There is, however, no contradiction, since these systems do not generally satisfy the assumptions of our obstruction.
First, learning dynamics need not follow a linear interpolation between two fixed probability distributions.
Second, attention and globally shared parameters allow long-range coordination without respecting the spatial locality assumed in our theorems.
Finally, autoregressive generation is a sequential process whose depth grows with the sequence length.

More generally, our result highlights the distinction between the convex structure of probability distributions and their dynamical accessibility.
When classical information is redundantly encoded throughout a many-body system, changing its probability distribution requires long-range coordination.
Thus, even in a purely classical setting, convexity of state space does not imply accessibility under local dynamics.

\subsection{A continuous family of mixed-state phases}

We now discuss the implications of our results for the classification of mixed-state phases.
Several approaches to this classification have been proposed~\cite{CoserPerezGarcia, SanZouHsieh, LessaChengWang, SangHsiehMarkovlength, SangLocalreversibility, Lilocallystable}.
One approach generalizes the characterization of gapped pure-state phases by replacing finite-depth local unitary circuits with finite-depth local quantum channels~\cite{CoserPerezGarcia, SanZouHsieh}.
Since local quantum channels can irreversibly erase correlations and map any state to a trivial product state, phase equivalence of mixed states requires connectivity in both directions: two families of states $\rho$ and $\sigma$ belong to the same phase if there exist finite-depth quantum channels $\mathcal E$ and $\mathcal F$ such that
\begin{align}
\|\mathcal E(\rho)-\sigma\|_1=o(1),
\qquad
\|\mathcal F(\sigma)-\rho\|_1=o(1).
\end{align}
We adopt this definition of mixed-state phases below.

Our results imply that a linear interpolation of many-body quantum states can yield a continuous family of distinct mixed-state phases.
The simplest example is
\begin{align}
\rho(p)=(1-p)|0^n\rangle\langle0^n|+p|1^n\rangle\langle1^n|.
\end{align}
Here, the onsite unitary $X^{\otimes n}$ implements $p\leftrightarrow1-p$, so the distinct phases within this family are labeled by $\min(p,1-p)$.
When the additional assumptions of Theorem~\ref{thm:support} or Theorem~\ref{thm:witness} hold, the mirror transformation is also ruled out, and every distinct $p\in(0,1)$ labels a different phase under two-way channel equivalence.

Another example is the interpolation between a pure toric-code ground state and the maximally mixed state,
\begin{align}
\rho(p)=(1-p)|\mathrm{TC}\rangle\langle\mathrm{TC}|+p\frac{I}{2^n}.
\end{align}
Although independent depolarizing noise connects the two endpoints by a depth-one local channel, preparing an interior mixture from the pure toric-code state requires depth $\Omega(L)$, as follows from the connected-correlation argument.
Furthermore, Theorem~\ref{thm:support} implies that distinct $p\in(0,1)$ belong to inequivalent mixed-state phases under two-way finite-depth channel connectivity.
This should be distinguished from varying the physical Pauli error rate, which can be achieved by local noise channels and may exhibit a coding transition.
Whether these states can be realized as equilibrium states of local Hamiltonians or stabilized by local dynamics is a separate physical question.

For comparison, conventional gapped pure-state phases remain unchanged along a smooth path of local Hamiltonians as long as the gap remains uniformly open, since the ground states are connected by quasi-adiabatic continuation.
Thus, unlike gapped pure-state phases, mixed-state phases defined through finite-depth local-channel connectivity can form a continuous family even along a linear interpolation between two fixed states.

\section{Discussion}
\label{sec:outlook}

The main lesson of this work is that convexity of quantum states does not, by itself, imply that linear interpolation can be implemented by shallow local quantum channels.
Even when two many-body states can be connected by shallow local quantum channels, changing their mixing probability generally requires long-range operations.
Our results have broad implications for quantum information theory, quantum many-body physics, and quantum gravity, as illustrated by the applications discussed in this paper.

Our results also suggest an intriguing resource-theoretic interpretation.
If finite-depth local quantum channels are taken as free operations, changing the mixing probability is not generically free.
This is in contrast to conventional resource theories, where probabilistic mixing of states is usually regarded as a free operation.
In particular, states $\rho(p)$ with different values of $p$ can belong to distinct sectors under finite-depth local quantum channels.
The resulting resource theory may therefore have a richer structure than conventional convex resource theories.
It would be interesting to revisit familiar entanglement and information-theoretic measures from this perspective, and to understand whether locality constraints reveal new operational properties in many-body systems.

Our results also have implications for the classification of mixed-state phases.
While linear interpolation can lead to a continuous family of distinct mixed-state phases under finite-depth local quantum channels, an interesting question is whether these states can be naturally realized and stabilized by local Hamiltonians or local dynamics.
Interestingly, recent work~\cite{xun2026localchannelinequivalenceanalyticsymmetrybroken} identified continuous families of distinct mixed-state phases among Gibbs states with spontaneously broken continuous symmetry, where an invariant related to the Goldstone-mode stiffness distinguishes states under local quantum channels.
These results suggest that continuous families of distinct mixed-state phases may arise in a broad range of physical settings.
A natural question is whether one can develop a systematic resource theory of mixed states, identifying new monotones or invariants that characterize their transformations under local quantum channels and their relation to quantum phases of matter.

Finally, it would be interesting to explore further implications for quantum gravity and holography.
Consider a local bulk degree of freedom near the center of the geometry, whose two states $|0\rangle$ and $|1\rangle$ are associated with different semiclassical configurations.
A local rotation $e^{i\theta\sigma_x}$ formally generates a superposition of these two states.
When viewed from a sufficiently large boundary subsystem, the resulting reduced state may be approximated by a linear interpolation,
\begin{align}
\rho_A(\theta)
\simeq
\cos^2\theta\,\rho_{A,0}
+
\sin^2\theta\,\rho_{A,1},
\end{align}
provided that the off-diagonal contributions are negligible.
Our results suggest that, when the corresponding boundary states satisfy the assumptions of our theorems, closely following this continuous rotation by local boundary dynamics may require a time that grows with the system size.
This raises an interesting question about how seemingly simple local bulk operations are represented on the boundary, particularly in view of the quantum-error-correcting structure of holography.
Such considerations may help clarify the relation between bulk locality and boundary complexity.

\subsection*{Acknowledgment}

We thank Tim Hsieh and Haruki Watanabe for discussions.
We acknowledge mild use of GPT5 and 6.
Research at Perimeter Institute is supported in part by the Government of Canada through the Department of Innovation, Science and Economic Development and by the Province of Ontario through the Ministry of Colleges and Universities. 
This work was supported by the Applied Quantum Computing Challenge Program at the National Research Council of Canada and the RIKEN TRIP initiative. R.K. is supported by JST PRESTO Grant Number JPMJPR26A8, Japan, JSPS KAKENHI Grant-in-Aid No.26K24517, and the Department of Applied Physics, the University of Tokyo. 

\appendix

\section{Proof of Theorem~\ref{thm:connected_correlation}}\label{app:connected}

Here, we focus on the proof based on second- and fourth-order connected correlation functions. 
Throughout this proof, we write $\theta_p(q)\equiv\theta^{(2,4)}_p(q)$ for brevity.

\subsubsection*{Connected correlation functions}

For a given quantum state $\mu$, the $m$-point connected correlator is defined by 
\begin{align}
C(O_1,\ldots,O_m;\mu)
\equiv
\left.
\frac{\partial^m}{\partial z_1\cdots\partial z_m}
\log\Tr\!\left[
\mu\exp\!\left(\sum_{j=1}^m z_jO_j\right)
\right]
\right|_{z_1=\cdots=z_m=0}
\label{eq:cumulant-definition}
\end{align}
where $O_j$ are supported on mutually disjoint regions.
In particular,
\begin{align}
C(O_1,O_2;\mu)
=
\langle O_1O_2\rangle_\mu
-
\langle O_1\rangle_\mu\langle O_2\rangle_\mu.
\end{align}
Writing $\delta O_i \equiv O_i-\langle O_i\rangle_\mu$, the four-point connected correlator is explicitly given by~\cite{KuboCumulant}
\begin{align}
C(O_1,O_2,O_3,O_4;\mu)
={}&
\langle\delta O_1\delta O_2\delta O_3\delta O_4\rangle_\mu
-C(O_1,O_2;\mu)C(O_3,O_4;\mu)\nonumber\\
&-C(O_1,O_3;\mu)C(O_2,O_4;\mu)
-C(O_1,O_4;\mu)C(O_2,O_3;\mu).
\label{eq:fourth-cumulant}
\end{align}

Assume that both $\rho_a$ and $\rho_b$ have decaying connected correlation functions. 
The interpolated state $\rho(p)$ can still have long-range correlations resulting from the classical mixing parameter $p$. 
This can be computed analytically as summarized in the following lemma.

\begin{lemma}[Connected correlators of linear interpolation]
\label{lem:interpolation-cumulant}
Let
\begin{align}
\rho(p)=(1-p)\rho_a+p\rho_b,
\qquad 0\leq p\leq1,
\end{align}
and let $O_1,\ldots,O_m$ be norm-bounded observables supported on mutually separated regions. 
Suppose that, for $\alpha=a,b$, every connected correlator involving between two and $m$ distinct observables satisfies 
\begin{align}
|C(O_{i_1},\ldots,O_{i_k};\rho_\alpha)|\leq\epsilon_{\mathrm{cl}},
\qquad
2\leq k\leq m.
\label{eq:lemma-clustering-assumption}
\end{align}
Then
\begin{align}
C(O_1,\ldots,O_m;\rho(p))
=
\kappa_m(p)
\prod_{i=1}^m
\left(
\langle O_i\rangle_{\rho_b}
-
\langle O_i\rangle_{\rho_a}
\right)
+O(\epsilon_{\mathrm{cl}}),
\label{eq:interpolation-cumulant}
\end{align}
where $\kappa_m(x)$ is the $m$-th cumulant of the Bernoulli distribution
\begin{align}
\kappa_m(x)
=
\left.
\frac{d^m}{d t^m}
\log\!\left[1+x(e^t-1)\right]
\right|_{t=0}
=
\sum_{r=1}^m
(-1)^{r-1}(r-1)!
\begin{Bmatrix}
 m \\ r
\end{Bmatrix}
x^r.
\end{align}
Here $\begin{Bmatrix}m\\r\end{Bmatrix}$ denotes a Stirling number of the second kind.
\end{lemma}

In other words, when the connected correlators of the endpoint states decay, the connected $m$-point correlators of the interpolated state factorize exactly into the $m$th Bernoulli cumulant $\kappa_m(p)$ of the mixing probability $p$ and the product of the endpoint one-point function differences $\left(
\langle O_i\rangle_{\rho_b}
-
\langle O_i\rangle_{\rho_a}
\right)$.

For the proof of the theorem, we will only need $m=2,4$: 
\begin{align}
\kappa_2(x)&=x(1-x),
\label{eq:kappa2}
\\
\kappa_4(x)&=x(1-x)\left[1-6x(1-x)\right].
\label{eq:kappa4}
\end{align}

\begin{proof}
Denote the connected correlator generating function for $\rho_a$ and $\rho_b$ by $f_a$ and $f_b$. The generating function for $\rho(p)$ is then given by
\begin{align}
h=\log\left( (1-p) e^{f_a}+pe^{f_b}\right).
\end{align}
Since connected correlators for $\rho_\alpha$ for $\alpha=a,b$ decay, we have
\begin{align}
\frac{\partial^2f_{\alpha}}{\partial z_1\partial z_2},\
\frac{\partial^3f_{\alpha}}{\partial z_1\partial z_2\partial z_3},\
\cdots, \
\frac{\partial^mf_{\alpha}}{\partial z_1\cdots\partial z_m}
=O(\epsilon_{\mathrm{cl}})
\end{align}
at $z_1=\cdots=z_m=0$.
By the chain rule, $\partial_{z_1}\cdots\partial_{z_m}h|_{\boldsymbol z=0}$ is a polynomial of the derivatives of $f_a$ and $f_b$ at $\boldsymbol z=0$ in which each $\partial_{z_i}$ appears at most once.
Since every such derivative with respect to two or more $z_i$ is $O(\epsilon_{\mathrm{cl}})$, we can replace $f_{\alpha}$ by its linear part up to $O(\epsilon_{\mathrm{cl}})$ errors:
\begin{align}
f_{\alpha}
=
w_{\alpha,1}z_1+\cdots+w_{\alpha,m}z_m,
\qquad
w_{\alpha,i}=\langle O_i\rangle_{\rho_{\alpha}},
\end{align}

Using the generating function $h$, we hope to derive an expression of connected correlators for $\rho(p)$.
Observe that the final result must be a polynomial of $w_{a,i}$ and $w_{b,i}$. 
If $w_{a,1}=w_{b,1}=w_1$, then we have
\begin{align}
h
&=
\log\left((1-p)e^{f_a}+pe^{f_b}\right)
\notag\\
&=
w_1z_1+
\log\Bigl(
 (1-p)\exp(w_{a,2}z_2+\cdots+w_{a,m}z_m)
 +p\exp(w_{b,2}z_2+\cdots+w_{b,m}z_m)
\Bigr),
\end{align}
implying
$\frac{\partial^mh}{\partial z_1\cdots\partial z_m}=0$, up to $O(\epsilon_{\mathrm{cl}})$ errors.
Hence the final result must contain a factor $\langle O_1\rangle_a-\langle O_1\rangle_b$. Repeating the argument for other $X_i$, we can conclude that the result must be in the form of r.h.s. of Eq.\eqref{eq:interpolation-cumulant}.

We now determine the polynomial $\kappa_m(p)$ by setting $\langle O_i\rangle_{\rho_a}=0$ and $\langle O_i\rangle_{\rho_b}=1$.
In other words, we set $f_a=0$ and $f_b=\sum_i z_i=f$.
We have
\begin{align}
\left.
\frac{\partial^mh}{\partial z_1\cdots\partial z_m}
\right|_{\boldsymbol z=0}
=
\left.
\frac{d^m}{df^m}
\log\left(1+p(e^f-1)\right)
\right|_{f=0}.
\end{align}
We can expand the logarithm as 
\begin{align}
\log\left(1+p(e^f-1)\right) = 
\sum_{k=1}^{\infty}
\frac{(-1)^{k-1}}{k}
p^k(e^f-1)^k.
\end{align}
Recall that the Stirling numbers of the second kind satisfy
\begin{align}
\frac{(e^f-1)^k}{k!}
=
\sum_{n=k}^{\infty}
\left\{
\begin{matrix}
n\\
k
\end{matrix}
\right\}
\frac{f^n}{n!}.
\end{align}
Hence, we have
\begin{align}
\log\left(1+p(e^f-1)\right)
&=
\sum_{k=1}^{\infty}
(-1)^{k-1}(k-1)!p^k
\sum_{n=k}^{\infty}
\left\{
\begin{matrix}
n\\
k
\end{matrix}
\right\}
\frac{f^n}{n!}
\notag\\
&=
\sum_{n=1}^{\infty}
\left[
\sum_{k=1}^{n}
(-1)^{k-1}(k-1)!
\left\{
\begin{matrix}
n\\
k
\end{matrix}
\right\}
p^k
\right]
\frac{f^n}{n!}.
\end{align}
It follows that 
\begin{align}
\left.
\frac{d^m}{df^m}
\log\left(1+p(e^f-1)\right)
\right|_{f=0}
=
\sum_{k=1}^{m}
(-1)^{k-1}(k-1)!
\left\{
\begin{matrix}
m\\
k
\end{matrix}
\right\}
p^k 
\equiv
\kappa_m(p).
\end{align}
Therefore,
\begin{align}
C(O_1,\ldots,O_m;\rho(p))
&=
\kappa_m(p)
\prod_{i=1}^m
\left(
\langle O_i\rangle_{\rho_b}
-
\langle O_i\rangle_{\rho_a}
\right)
+
O(\epsilon_{\mathrm{cl}}).
\end{align}
This proves Eq.~\eqref{eq:interpolation-cumulant}.
\end{proof}

\subsubsection*{Connected correlations under local quantum channels}

Next, we show that a finite-depth local quantum channel preserves the decay of connected correlations. 
This is essentially due to a standard observation that a local observable spreads only within a bounded backward light cone. 

\begin{lemma}[Connected correlations under local channels]
\label{lem:local-channel-clustering}
Let $\rho$ have decaying connected correlations
\begin{align}
C(O_1,\ldots,O_k;\mathcal \rho) = O(\epsilon_{\mathrm{cl}})
\end{align}
for bounded observables $O_j$ supported on spatially disjoint regions $R_j$.
Let $\mathcal E$ be a local quantum channel whose backward light-cone evolution keeps the regions $R_j$ spatially disjoint.
Then, $\mathcal E(\rho)$ also has decaying connected correlations
\begin{align}
C(O_1,\ldots,O_k;\mathcal E(\rho)) = O(\epsilon_{\mathrm{cl}})
\end{align}
for bounded observables $O_j$.
\end{lemma}

\begin{figure}
\centering
{
\includegraphics[width=0.5\textwidth]{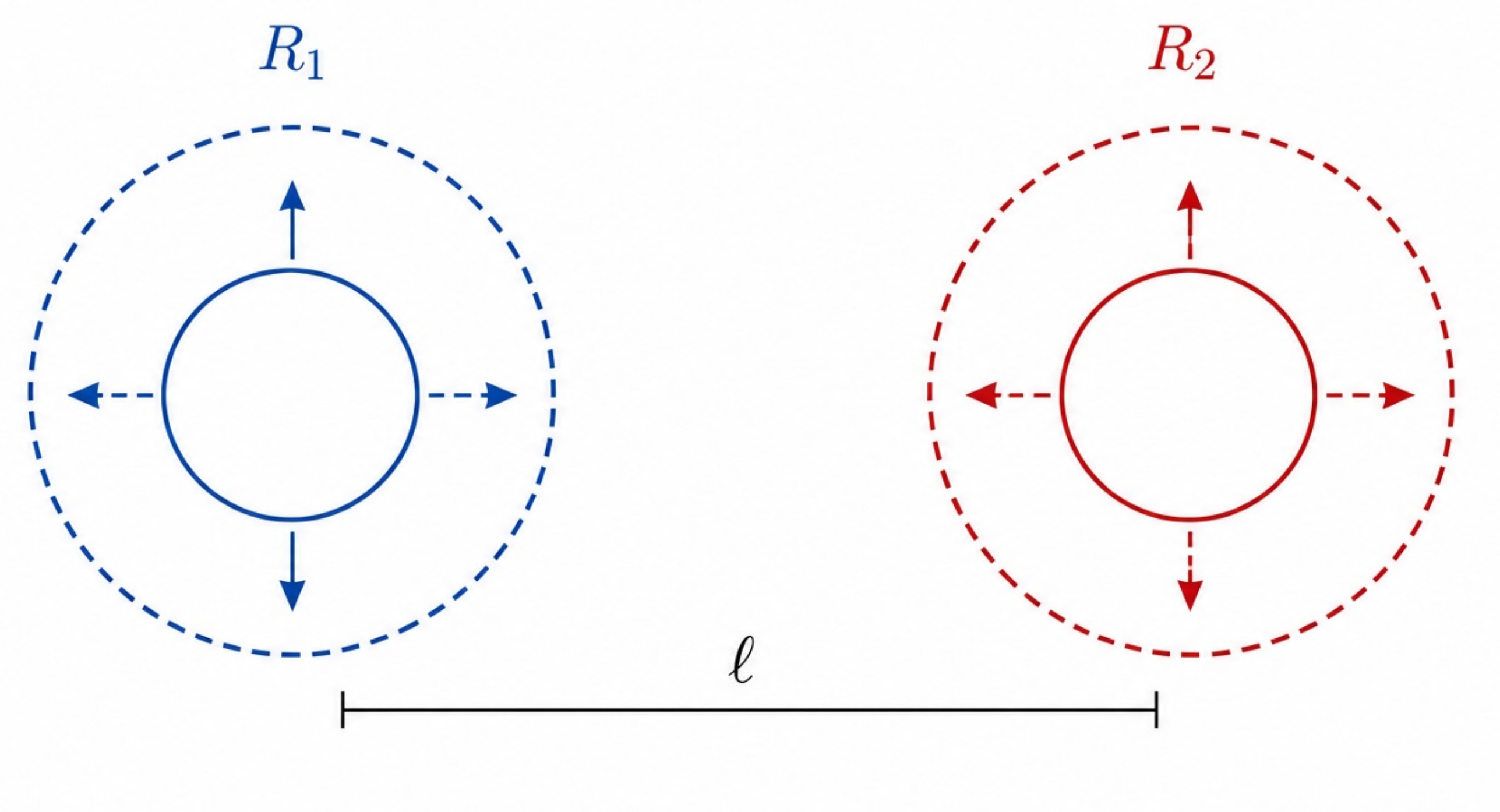}
}
\caption{Mutually separated regions after light-cone evolution.
}
\label{fig_separated}
\end{figure}

\begin{proof}
Consider a Stinespring dilation of a local channel $\mathcal E$ with a product ancilla
state $\tau_A = |0_A\rangle\langle0_A|$ and a finite-depth local unitary $U$ such that
\begin{align}
\mathcal E(\rho)
=
\Tr_A\!\left[
U(\rho\otimes\tau_A)U^\dagger
\right].
\label{eq:local-stinespring}
\end{align}
For each output observable $O_i$, define
\begin{align}
\widetilde O_i 
= U^\dagger(O_i\otimes I_A)U, \qquad \|\widetilde O_i\|
= \|O_i\| \leq 1
\label{eq:pulled-back-observable}
\end{align}
which remain mutually separated by assumption. Also define 
\begin{align}
\widehat O_i
=
\langle0_{A}|
\widetilde O_i
|0_{A}\rangle, \qquad \|\widehat O_i\|
\leq
\|\widetilde O_i\|
\leq
1
\end{align}
which remain mutually separated and have bounded norm.

By construction, for every nonempty subset $S\subseteq\{1,\ldots,k\}$, we have
\begin{align}
\left\langle
\prod_{i\in S}O_i
\right\rangle_{\mathcal E(\rho)}
=
\left\langle
\prod_{i\in S}\widehat O_i
\right\rangle_{\rho}.
\label{eq:moment-pullback-channel}
\end{align}
Since a connected correlator can be fully determined by the corresponding moments, Eq.~\eqref{eq:moment-pullback-channel} implies
\begin{align}
C(O_1,\ldots,O_k;\mathcal E(\rho))
=
C(\widehat O_1,\ldots,\widehat O_k;\rho).
\label{eq:cumulant-pullback-channel}
\end{align}
Due to the clustering for $\rho$ with $\|\widehat O_i\| \leq 1$, the RHS is $O(\epsilon_{\mathrm{cl}})$.
Hence, we obtain 
\begin{align}
C(O_1,\ldots,O_k;\mathcal E(\rho))
=
O(\epsilon_{\mathrm{cl}}).
\end{align}
\end{proof}

\subsubsection*{Obstruction from second- and fourth-order connected correlations}

We are now ready to prove theorem~\ref{thm:connected_correlation}. Consider mutually disjoint local observables $O_1,\ldots,O_4$ satisfying
\begin{align}
d_i \equiv \Tr \left[ O_i(\rho_b-\rho_a) \right],
\qquad
|d_i| \geq \Delta
\label{eq:distinguishing-observables}
\end{align}
for $i=1,\ldots,4$ with some positive constant $\Delta$.
Define the second and fourth cumulants of a Bernoulli random variable by
\begin{align}
\kappa_2(x)
&=
x(1-x),
\\
\kappa_4(x)
&=
x(1-x)
\left[
1-6x(1-x)
\right].
\label{eq:bernoulli-cumulants-two-four}
\end{align}

Let
\begin{align}
\omega_\alpha \equiv \mathcal{E}(\rho_\alpha), 
\qquad
\omega \equiv \mathcal E(\rho(p)) = (1-p)\omega_a+p\omega_b. \label{eq:channel-output-decomposition}
\end{align}
By lemma~\ref{lem:local-channel-clustering}, the states $\omega_a$ and $\omega_b$ have decaying connected correlations.
Define
\begin{align}
\widetilde d_i
\equiv
\Tr\!\left[
O_i(\omega_b-\omega_a)
\right].
\label{eq:channel-output-difference}
\end{align}
Applying Lemma~\ref{lem:interpolation-cumulant} to the interpolation
in Eq.~\eqref{eq:channel-output-decomposition}, we obtain
\begin{align}
C(O_1,O_2;\omega)
&=
\kappa_2(p)\widetilde d_1\widetilde d_2
+
O(\epsilon_{\mathrm{cl}}),
\label{eq:channel-two-point-12}
\\
C(O_3,O_4;\omega)
&=
\kappa_2(p)\widetilde d_3\widetilde d_4
+
O(\epsilon_{\mathrm{cl}}),
\label{eq:channel-two-point-34}
\\
C(O_1,O_2,O_3,O_4;\omega)
&=
\kappa_4(p)
\prod_{i=1}^4\widetilde d_i
+
O(\epsilon_{\mathrm{cl}}).
\label{eq:channel-four-point}
\end{align}

Consider the following combination of two-point and four-point connected correlators:
\begin{align}
D_p(\rho)
\equiv
\kappa_2(p)^2 C(O_1,O_2,O_3,O_4;\rho) -\kappa_4(p) C(O_1,O_2;\rho) C(O_3,O_4;\rho). \label{eq:def-Dp}
\end{align}
Substituting Eqs.~\eqref{eq:channel-two-point-12}--\eqref{eq:channel-four-point},
we find
\begin{align}
D_p(\omega)
=
O(\epsilon_{\mathrm{cl}}).
\label{eq:Dp-channel-output}
\end{align}
Since $\eta \equiv \left\| \omega-\rho(q) \right\|_1$, we have 
$D_p(\rho(q)) = D_p(\omega) + O(\eta)$.
Hence, we have
\begin{align}
D_p(\rho(q)) = O(\epsilon_{\mathrm{cl}}+\eta).
\label{eq:Dp-target-bound}
\end{align}

We next evaluate $D_p(\rho(q))$ directly on
\begin{align}
\rho(q)
=
(1-q)\rho_a+q\rho_b.
\end{align}
Applying Lemma~\ref{lem:interpolation-cumulant} gives
\begin{align}
C(O_1,O_2;\rho(q))
&=
\kappa_2(q)d_1d_2
+
O(\epsilon_{\mathrm{cl}}),
\\
C(O_3,O_4;\rho(q))
&=
\kappa_2(q)d_3d_4
+
O(\epsilon_{\mathrm{cl}}),
\\
C(O_1,O_2,O_3,O_4;\rho(q))
&=
\kappa_4(q)
\prod_{i=1}^4d_i
+
O(\epsilon_{\mathrm{cl}}).
\end{align}
Substituting these expressions into Eq.~\eqref{eq:def-Dp}, we find
\begin{align}
D_p(\rho(q))
&=
\theta_p(q)
\prod_{i=1}^4d_i
+
O(\epsilon_{\mathrm{cl}}).
\label{eq:Dp-target-evaluation}
\end{align}
where 
\begin{align}
\theta_p(q)
&\equiv
\kappa_2(p)^2\kappa_4(q)
-
\kappa_4(p)\kappa_2(q)^2
\nonumber\\
&=
p(1-p)q(1-q)
\left[
p(1-p)-q(1-q)
\right].
\label{eq:theta-factorization}
\end{align}
This implies
\begin{align}
\left|
\theta_p(q)
\right|
\left|
\prod_{i=1}^4d_i
\right|
\leq
O(\epsilon_{\mathrm{cl}}+\eta).
\end{align}
Using $|d_i|\geq\Delta$, we obtain the following constraint
\begin{align}
\left|
\theta_p(q)
\right|
\leq
O\!\left(
\frac{\epsilon_{\mathrm{cl}}+\eta}{\Delta^4}
\right).
\label{eq:finite-error-theta-bound}
\end{align}

For $q\neq p,1-p$, Eq.~\eqref{eq:theta-factorization} gives $\theta_p(q)\neq0$.
Taking $\eta_0$ to be a sufficiently small constant multiple of $\Delta^4|\theta_p(q)|$, Eq.~\eqref{eq:finite-error-theta-bound} gives $\epsilon_{\mathrm{cl}}\geq\eta_0$ whenever $\eta\leq\eta_0$.
Now place $O_1,\ldots,O_4$ at mutual distances $\Theta(L)$, and suppose that the depth is at most $c_0L$ with $c_0$ small enough.
Then the backward light cones remain separated by $\Theta(L)$, so $\epsilon_{\mathrm{cl}}\to0$ as $L\to\infty$, which contradicts $\epsilon_{\mathrm{cl}}\geq\eta_0$ for large $L$.
This proves Theorem~\ref{thm:connected_correlation}.

\subsubsection*{Three-point correlators}

The connected-correlation obstruction can also be derived using three distant observables and connected correlators only through third order. Let
\begin{align}
C_{ij}(\mu)
&\equiv
C(O_i,O_j;\mu),
\\
C_{123}(\mu)
&\equiv
C(O_1,O_2,O_3;\mu).
\end{align}
Using
\begin{align}
\kappa_3(x)
=
x(1-x)(1-2x),
\end{align}
consider
\begin{align}
D_p^{(3)}(\mu)
\equiv
\kappa_2(p)^3 C_{123}(\mu)^2
-
\kappa_3(p)^2
C_{12}(\mu)C_{23}(\mu)C_{31}(\mu).
\label{eq:three-point-invariant}
\end{align}
This combination satisfies 
\begin{align}
D_p^{(3)}(\omega) = O(\epsilon_{\mathrm{cl}}).
\end{align}
Hence, if
$\mathcal E(\rho(p))$ is $\eta$-close to $\rho(q)$, then
\begin{align}
D_p^{(3)}(\rho(q))
=
O\!\left(
\eta+\epsilon_{\mathrm{cl}}
\right).
\end{align}
Direct evaluation on $\rho(q)$ gives
\begin{align}
D_p^{(3)}(\rho(q))
={}&
\left[
p(1-p)q(1-q)
\right]^2
\left[
p(1-p)-q(1-q)
\right]
\prod_{i=1}^3 d_i^2
+
O\!\left(
\epsilon_{\mathrm{cl}}
\right).
\end{align}
Therefore,
\begin{align}
\left[
p(1-p)q(1-q)
\right]^2
\left|
p(1-p)-q(1-q)
\right|
\Delta^6
\leq
O\!\left(
\eta+\epsilon_{\mathrm{cl}}
\right).
\label{eq:three-point-finite-error}
\end{align}
For fixed $p,q\in(0,1)$ and vanishing errors, this again implies
\begin{align}
q=p
\qquad\text{or}\qquad
q=1-p.
\end{align}
Thus, clustering through third order is already sufficient, although
the finite-error dependence on the local distinguishability gap is
slightly weaker than in the fourth-order construction.

\section{Proof of Theorem~\ref{thm:support}}
\label{app:support-proof}

In this appendix, we first show that two-point clustering and reliable local binary tests rule out non-mirror changes of the mixing parameter by shallow local channels.
We then use the local-support condition to rule out the mirror transformation at fixed depth.
We also verify the condition for Pauli-noisy stabilizer states and construct an approximate mirror channel with growing range.

\subsection{Proof of Corollary~\ref{cor:two-point-obstruction}}
\label{app:two-point-proof}

\subsubsection*{Obstruction from two-point correlation clustering}

In the first part of the proof, we establish the $\Omega(L)$-depth obstruction for $q\neq p,1-p$, thereby proving Corollary~\ref{cor:two-point-obstruction}.

Let $\omega_\alpha \equiv \mathcal{E}(\rho_{\alpha})$ and $\omega \equiv \mathcal E(\rho(p)) =(1-p)\omega_a+p\omega_b$. 
Define the local output error on $R$ by $\eta_R \equiv \left\| \omega_R-\rho(q)_R \right\|_1$.
Consider two mutually distant regions $R_1$ and $R_2$, and let $R$ be a region containing $R_1\cup R_2$. 
Let $0\leq X_i\leq I$ ($i=1,2$) be the local binary tests in Corollary~\ref{cor:two-point-obstruction}.
Define their maximum decoding error by
\begin{align}
\epsilon_* \equiv \max_{i=1,2}\left\{1-\Tr(X_i\rho_a),\,\Tr(X_i\rho_b)\right\}.
\end{align}
By assumption, we have
\begin{align}
\Tr(X_i\rho_a) = 1-O(\epsilon_*), \qquad \Tr(X_1X_2\rho_a) = 1-O(\epsilon_*)
\label{eq:spectral-a-expectations}
\end{align}
while
\begin{align}
\Tr(X_i\rho_b) \leq \epsilon_*.
\end{align}
Since $0 \leq X_1X_2 \leq X_i \leq I$, we have
\begin{align}
0 \leq \Tr(X_1X_2\rho_b) \leq \epsilon_*.
\end{align}
For the support-projector choice $X_i=\Pi_{a,R_i}$, we have $\epsilon_* = \max_{i=1,2}\epsilon_{\mathrm{ov}}(R_i)$.

Hence, it follows that
\begin{align}
\Tr(X_i\rho(q)) &= 1-q + O\! \left( \epsilon_* \right)
\label{eq:spectral-target-one-point}
\\
\Tr(X_1X_2\rho(q)) &= 1-q + O\! \left( \epsilon_* \right).
\label{eq:spectral-target-two-point}
\end{align}

Define
\begin{align}
A_i &\equiv \Tr(X_i\omega_a),\ \ \quad \qquad B_i \equiv \Tr(X_i\omega_b),
\\
A_{12}&\equiv\Tr(X_1X_2\omega_a),\qquad B_{12}\equiv\Tr(X_1X_2\omega_b).
\end{align}
We then obtain
\begin{align}
(1-p)A_i+pB_i &= 1-q + O\!\left(\epsilon_*+\eta_R \right),
\qquad i=1,2,
\label{eq:spectral-one-point-equations}
\\
(1-p)A_{12}+pB_{12} &= 1-q + O\!\left( \epsilon_*+\eta_R \right).
\label{eq:spectral-two-point-equation}
\end{align}
Subtracting Eq.~\eqref{eq:spectral-two-point-equation} from  Eq.~\eqref{eq:spectral-one-point-equations} gives
\begin{align}
(1-p)(A_i-A_{12}) + p(B_i-B_{12}) = O\!\left( \epsilon_*+\eta_R \right).
\end{align}
Since $X_1X_2\leq X_i$, both terms on the left-hand side are nonnegative. Hence, we have
\footnote{
Here, $p,1-p$ are fixed and the error $\epsilon_*+\eta_R$ is taken sufficiently small.
}
\begin{align}
A_i-A_{12} =
O\!\left(\epsilon_*+\eta_R\right),
\qquad
B_i-B_{12} =
O\!\left( \epsilon_*+\eta_R \right).
\label{eq:spectral-equal-expectations}
\end{align}

Recall that $\rho_a$ and $\rho_b$ have clustering of two-point correlation functions. 
Then, since $\mathcal{E}$ is a finite-depth local quantum channel, $\omega_a$ and $\omega_b$ also have clustering (lemma~\ref{lem:local-channel-clustering})
\begin{align}
A_{12}=A_1 A_2 + O\!\left(\epsilon_{\mathrm{cl}}(\ell)\right),
\qquad
B_{12}=B_1 B_2 + O\!\left(\epsilon_{\mathrm{cl}}(\ell)\right)
\label{eq:spectral-factorization}
\end{align}
where $\ell$ denotes the separation between the backward light cones of $R_1$ and $R_2$.
Combining Eqs.~\eqref{eq:spectral-equal-expectations} and \eqref{eq:spectral-factorization}, we find
\begin{align}
A_1(1-A_2)=
O(\delta_{R,\ell}),\quad
A_2(1-A_1)= O(\delta_{R,\ell}),
\quad
B_1(1-B_2) = O(\delta_{R,\ell}),\quad
B_2(1-B_1)=O(\delta_{R,\ell})
\label{eq:spectral-binary-relations}
\end{align}
where 
\begin{align}
\delta_{R,\ell} \equiv \epsilon_*+\eta_R  + \epsilon_{\mathrm{cl}}(\ell).
\end{align}

These relations imply that 
\begin{align}
A_1 \approx A_2, \qquad B_1 \approx B_2.
\end{align}
Furthermore, they must be close to either $0$ or $1$:
\begin{align}
A_j \approx 0,1  \qquad B_j \approx 0,1.
\end{align}
Since $p,q\in(0,1)$ are fixed, both $A_i$ and $B_i$ cannot approach $0$, nor can both approach $1$.
This leaves only two possibilities:
\begin{align}  
A_i = 1-O(\delta_{R,\ell}), \qquad B_i = O(\delta_{R,\ell}),  \label{eq:spectral-direct-orientation} 
\end{align} 
which gives 
\begin{align} 
q = p+O(\delta_{R,\ell}),  
\end{align} 
or 
\begin{align} 
A_i = O(\delta_{R,\ell}), \qquad B_i = 1-O(\delta_{R,\ell}),  \label{eq:spectral-swapped-orientation} 
\end{align} 
which gives 
\begin{align} 
q = 1-p+O(\delta_{R,\ell}). 
\end{align} 
Taking both witness regions large and keeping their backward light cones separated by a distance $\Theta(L)$, one obtains the depth-$\Omega(L)$ obstruction.

\subsection{Proof of Theorem~\ref{thm:support}}

\subsubsection*{Excluding the mirror path}

\begin{figure}
\centering
{
\includegraphics[width=0.5\textwidth]{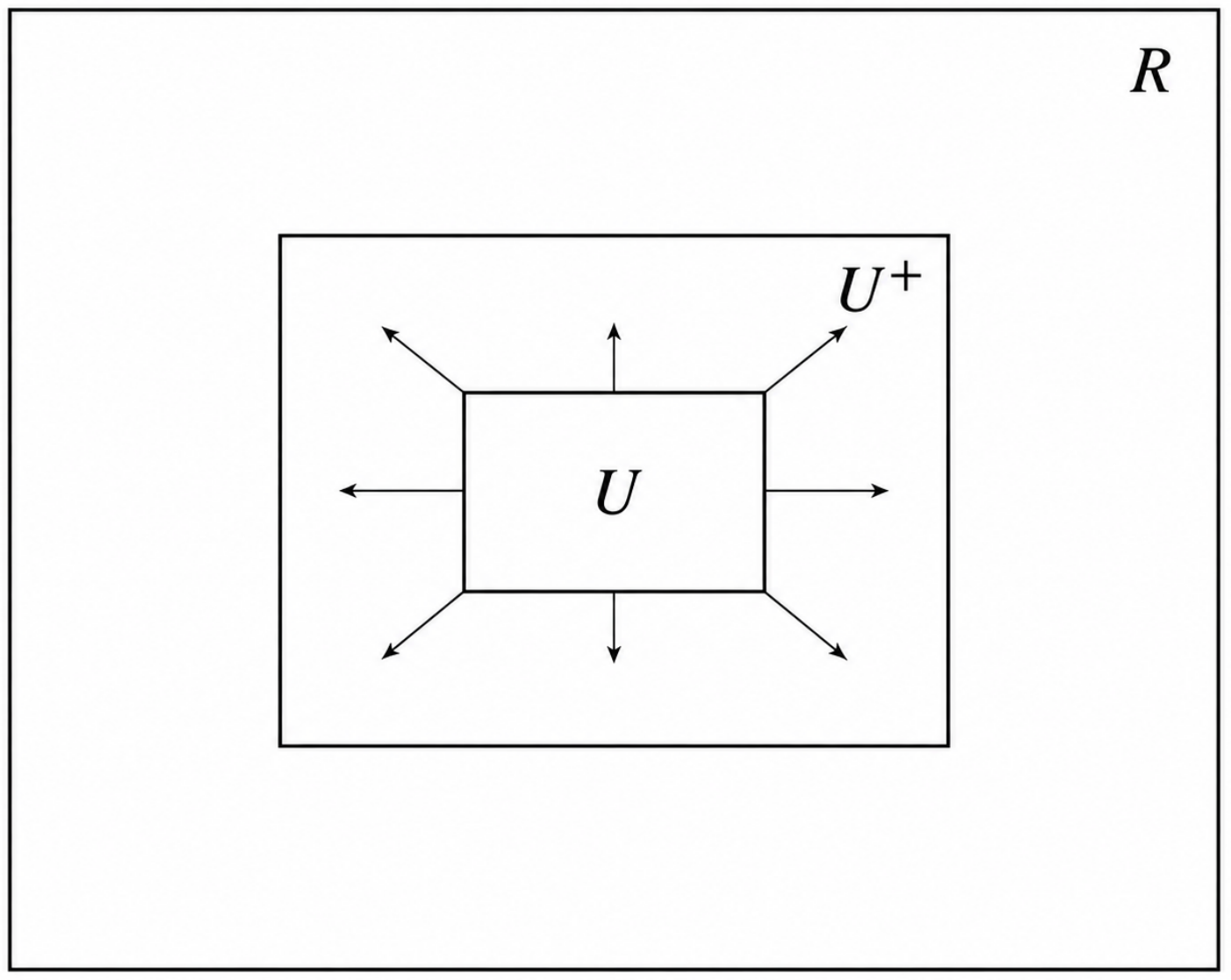}
}
\caption{Regions $U$, $U^{+}$, and $R$.
}
\label{fig_U}
\end{figure}

It remains to exclude the second possibility.
For a region $S$, write $X_S\equiv\Pi_{a,S}$, $A_S\equiv\Tr(X_S\omega_a)$, and $B_S\equiv\Tr(X_S\omega_b)$.
Applying the preceding two-region argument to $S$ and a distant region $S'$ of comparable size gives $A_S=O(\delta_{S,\ell})$ and $1-B_S=O(\delta_{S,\ell})$ in the mirror orientation, where $\delta_{S,\ell}\equiv\max\{\epsilon_{\mathrm{ov}}(S),\epsilon_{\mathrm{ov}}(S')\}+\eta_{S\cup S'}+\epsilon_{\mathrm{cl}}(\ell)$.
Choose regions 
\begin{align} 
U \subseteq U^+ \subseteq R, 
\end{align} 
where $U^+$ is the backward light-cone enlargement of $U$ under $\mathcal E$ (Fig.~\ref{fig_U}). 
We first choose $U$ sufficiently large that $A_U<1/2$, and then keep it fixed.
For a fixed-depth channel, $U^+$ is then a finite-size region as well.
We subsequently choose $R$ arbitrarily large, while keeping it well separated from another large test region.
Since the support projectors satisfy $X_R\leq X_U\otimes I_{R\setminus U}$, we have $B_U \geq B_R$ and obtain 
\begin{align} 
1-B_U \leq 1-B_R = O(\delta_{R,\ell}). \label{eq:spectral-BU-rejection} 
\end{align} 
By the local-support condition on $U^+$, 
\begin{align} 
\rho_{b,U^+} \geq \epsilon_{\mathrm{ov}}(U^+)\rho_{a,U^+}. \label{eq:spectral-local-component} 
\end{align} 

Locality of $\mathcal E$ gives a quantum channel $\mathcal E_U : U^+ \mapsto U$
such that
\begin{align}
\omega_{\alpha,U}
=
\mathcal E_U(\rho_{\alpha,U^+}),
\qquad
\alpha=a,b.
\end{align}
Applying $\mathcal E_U$ to
Eq.~\eqref{eq:spectral-local-component} yields
\begin{align}
\omega_{b,U}
\geq
\epsilon_{\mathrm{ov}}(U^+)\omega_{a,U}.
\end{align}
Evaluating this operator inequality with $I-X_U\geq0$, we find
\begin{align}
1-B_U
\geq
\epsilon_{\mathrm{ov}}(U^+)(1-A_U).
\end{align}
Hence, we obtain
\begin{align}
1-A_U
\leq
O\!\left(
\frac{
\delta_{R,\ell}
}{
\epsilon_{\mathrm{ov}}(U^+)
}
\right).
\label{eq:spectral-AU-acceptance}
\end{align}
Since $A_U<1/2$, the mirror path therefore requires
\begin{align}
\epsilon_{\mathrm{ov}}(U^+) \lesssim \delta_{R,\ell}.
\end{align}

As $R$ and the separation between the two large test regions increase, $\delta_{R,\ell}$ vanishes, whereas $\epsilon_{\mathrm{ov}}(U^+)>0$ remains fixed.
This is a contradiction, proving that the mirror transformation cannot be implemented by a constant-depth quantum channel.

\subsection{Pauli-noisy stabilizer state}
\label{app:noisy-toric}

Here we show that the local-support condition in Eq.~\eqref{eq:local-component-condition} holds exactly for a toric-code state subject to stochastic Pauli noise. 
The argument applies more generally to any stabilizer state.

Let $|\psi\rangle$ be a stabilizer state with stabilizer group $\mathcal S$.
Let $\mathcal S_R$ be the stabilizer subgroup on a region $R$. 
Choosing independent generators $S_1,\ldots, S_m$ of $\mathcal S_R$, the reduced state is given by 
\begin{align}
\rho_{a,R} = \frac{1}{2^{|R|-m}}\prod_{j=1}^m \frac{I+S_j}{2}
\end{align}
For each syndrome $s=(s_1,\ldots,s_m)\in\{0,1\}^m$, define
\begin{align}
\Pi_{s,R} = \prod_{j=1}^m \frac{I+(-1)^{s_j}S_j}{2}.
\end{align}
The projectors associated with distinct syndromes are mutually orthogonal:
\begin{align}
\Pi_{s,R}\Pi_{s',R} = 0 \qquad (s\neq s').
\end{align}

Consider a stochastic Pauli channel
\begin{align}
\mathcal N(\rho) = \sum_E p_E E\rho E^\dagger,
\end{align}
where the sum runs over Pauli operators $E$. 
Writing $E=E_R\otimes E_{\bar R}$, define the local syndrome $s(E)$ by
\begin{align}
E_R S_j = (-1)^{s_j(E)}S_j E_R.
\end{align}
The reduced state associated with the error $E$ is $\rho_{s(E),R}$. 
Thus, the noisy reduced state admits the orthogonal syndrome decomposition
\begin{align}
\rho_{b,R}
\equiv
\Tr_{\bar R}
\left[
\mathcal N
\bigl(
|\psi\rangle\langle\psi|
\bigr)
\right]
=
\sum_s p_s(R)\rho_{s,R},
\label{eq:noisy-stabilizer-syndrome-decomposition}
\end{align}
where $p_s(R) = \sum_{E:\,s(E)=s}p_E$.

The trivial-syndrome sector is precisely the original reduced state, $\rho_{0,R}=\rho_{a,R}$. Therefore,
\begin{align}
\rho_{b,R}
=
p_0(R)\rho_{a,R}
+
\sum_{s\neq0}p_s(R)\rho_{s,R}
\geq
p_0(R)\rho_{a,R}.
\label{eq:noisy-stabilizer-positive-component}
\end{align}
Moreover, orthogonality of the syndrome sectors gives
\begin{align}
\Tr(\rho_{a,R}\rho_{b,R})
=
p_0(R)\Tr(\rho_{a,R}^2).
\end{align}
It follows that
\begin{align}
\epsilon_{\mathrm{ov}}(R)
\equiv
\frac{
\Tr(\rho_{a,R}\rho_{b,R})
}{
\Tr(\rho_{a,R}^2)
}
=
p_0(R).
\end{align}
Hence, we obtain
\begin{align}
\rho_{b,R}
\geq
\epsilon_{\mathrm{ov}}(R)\rho_{a,R}.
\end{align}

\subsection{Approximate mirror map}\label{app:mirror_map}

Here, we present an approximate mirror map for theorem~\ref{thm:support} by focusing on the interpolation between a product state and a maximally mixed state. 

Consider a one-dimensional system of $L=Mr$ qubits divided into
$M$ blocks of $r$ qubits. Define
\begin{align}
\alpha_r
=
\ket{0^r}\!\bra{0^r},
\qquad
\beta_r
=
\frac{I}{2^r},
\end{align}
so that
\begin{align}
\rho_a
=
\alpha_r^{\otimes M}
=
\ket{0^L}\!\bra{0^L},
\qquad
\rho_b
=
\beta_r^{\otimes M}
=
\frac{I}{2^L}.
\end{align}

On each block, consider the measure-and-prepare channel
\begin{align}
\Phi_r(\xi)
=
\Tr(\alpha_r\xi)\,\beta_r
+
\Tr[(I-\alpha_r)\xi]\,\alpha_r.
\label{eq:block-swap-channel}
\end{align}
This channel maps
\begin{align}
\Phi_r(\alpha_r)
&=
\beta_r,
\\
\Phi_r(\beta_r)
&=
2^{-r}\beta_r+(1-2^{-r})\alpha_r
\equiv
\gamma_r.
\end{align}
Since
\begin{align}
\|\gamma_r-\alpha_r\|_1
=
2^{-r}\|\beta_r-\alpha_r\|_1
\leq
2^{1-r},
\end{align}
the blockwise channel
\begin{align}
\Phi
=
\Phi_r^{\otimes M}
\end{align}
satisfies
\begin{align}
\Phi(\rho_a)
&=
\rho_b,
\\
\left\|
\Phi(\rho_b)-\rho_a
\right\|_1
&\leq
M\|\gamma_r-\alpha_r\|_1
\leq
2M2^{-r}.
\label{eq:block-swap-global-error}
\end{align}

Therefore, for
\begin{align}
\rho(p)
=
(1-p)\rho_a+p\rho_b,
\end{align}
linearity gives
\begin{align}
\left\|
\Phi(\rho(p))-\rho(1-p)
\right\|_1
&=
p\left\|
\gamma_r^{\otimes M}-\rho_a
\right\|_1
\nonumber\\
&\leq
2pM2^{-r}
=
2p\,\frac{L}{r}\,2^{-r}.
\label{eq:block-swap-interpolation-error}
\end{align}
Thus, choosing $r=C\log_2L$ with $C>1$ yields polynomially vanishing error, showing that the logarithmic limitation of the mirror-depth bound is intrinsic.

\section{Proof of Theorem~\ref{thm:witness}}
\label{app:witness-proof}

In this appendix, we prove that two-point clustering and a robust local witness rule out changes of the mixing parameter by sufficiently shallow local quantum channels, including the mirror transformation.

Suppose, for contradiction, that $\mathcal E$ has depth $d \leq c_0L$. 
Define
$\omega_\alpha
\equiv
\mathcal E(\rho_\alpha)$,
$\omega
\equiv
\mathcal E(\rho(p))
=
(1-p)\omega_a+p\omega_b$,
and
$\eta
\equiv
\left\|
\omega-\rho(q)
\right\|_1$.
Choose two mutually distant connected regions $R_1$ and $R_2$, each
of linear size $\Theta(L)$ and separated by a distance $\Theta(L)$.
For sufficiently small $c_0$, their backward light cones under
$\mathcal E$ remain separated by a distance $\Theta(L)$. Let $W_i$
be the corresponding robust witnesses, with $0 \leq W_i \leq I$ for $i=1,2$.

The robust-witness condition gives
\begin{align}
\Tr(W_i\rho_a)
&\geq
1-\epsilon_{\mathrm{wit}}(R),
\label{eq:robust-a-one-region}
\\
\Tr(W_i\rho_b)
&\leq
\epsilon_{\mathrm{wit}}(R),
\label{eq:robust-b-one-region}
\\
\Tr(W_i\omega_b)
&\leq
\epsilon_{\mathrm{wit}}(R).
\label{eq:robust-output-b-one-region}
\end{align}
Since the two witnesses have disjoint supports, we have
\begin{align}
0
\leq
W_1W_2
\leq
W_i,
\qquad
I-W_1W_2
\leq
(I-W_1)+(I-W_2).
\end{align}
It follows that
\begin{align}
\Tr(W_1W_2\rho_a)
&\geq
1-2\epsilon_{\mathrm{wit}}(R),
\label{eq:robust-a-two-region}
\\
\Tr(W_1W_2\rho_b)
&\leq
\epsilon_{\mathrm{wit}}(R),
\label{eq:robust-b-two-region}
\\
\Tr(W_1W_2\omega_b)
&\leq
\epsilon_{\mathrm{wit}}(R).
\label{eq:robust-output-b-two-region}
\end{align}
Consequently,
\begin{align}
\Tr(W_i\rho(q))
&=
1-q
+
O\!\left(
\epsilon_{\mathrm{wit}}(R)
\right),
\label{eq:robust-target-one-region}
\\
\Tr(W_1W_2\rho(q))
&=
1-q
+
O\!\left(
\epsilon_{\mathrm{wit}}(R)
\right).
\label{eq:robust-target-two-region}
\end{align}

Define
\begin{align}
A_i
&\equiv
\Tr(W_i\omega_a),
\qquad
i=1,2,
\\
A_{12}
&\equiv
\Tr(W_1W_2\omega_a).
\end{align}
By linearity of the channel,
\begin{align}
\Tr(W_i\omega)
&=
(1-p)A_i
+
p\Tr(W_i\omega_b),
\\
\Tr(W_1W_2\omega)
&=
(1-p)A_{12}
+
p\Tr(W_1W_2\omega_b).
\end{align}
Since $\|\omega-\rho(q)\|_1\leq\eta$, we also have
\begin{align}
\Tr(W_i\omega)
&=
\Tr(W_i\rho(q))
+
O(\eta),
\\
\Tr(W_1W_2\omega)
&=
\Tr(W_1W_2\rho(q))
+
O(\eta).
\end{align}
Combining these relations with
Eqs.~\eqref{eq:robust-output-b-one-region}, \eqref{eq:robust-output-b-two-region}, \eqref{eq:robust-target-one-region}, and
\eqref{eq:robust-target-two-region}, we obtain
\begin{align}
(1-p)A_i
&=
1-q
+
O\!\left(
\epsilon_{\mathrm{wit}}(R)+\eta
\right),
\qquad i=1,2, \label{eq:robust-Ai-equations}
\\
(1-p)A_{12}
&=
1-q
+
O\!\left(
\epsilon_{\mathrm{wit}}(R)+\eta
\right).\label{eq:robust-A12-equation}
\end{align}

By the clustering assumption on $\rho_a$ and Lemma~\ref{lem:local-channel-clustering},
\begin{align}
A_{12}
=
A_1A_2
+
O\!\left(
\epsilon_{\mathrm{cl}}(\ell)
\right),
\label{eq:robust-A-clustering}
\end{align}
where $\ell$ denotes the separation between the backward light
cones of $R_1$ and $R_2$.

Using Eq.~\eqref{eq:robust-A-clustering} together with
Eqs.~\eqref{eq:robust-Ai-equations} and
\eqref{eq:robust-A12-equation}, we obtain
\begin{align}
(1-p)(1-q)
=
(1-q)^2
+
O\!\left(
\epsilon_{\mathrm{wit}}(R)
+
\epsilon_{\mathrm{cl}}(\ell)
+
\eta
\right).
\end{align}
Equivalently,
\begin{align}
(1-q)(q-p)
=
O\!\left(
\epsilon_{\mathrm{wit}}(R)
+
\epsilon_{\mathrm{cl}}(\ell)
+
\eta
\right).
\label{eq:robust-final-error-bound}
\end{align}
In particular, for channels of depth $o(L)$ with $\eta=o(1)$, the robust-witness error can be made arbitrarily small, so the right-hand side vanishes in the thermodynamic limit, giving
\begin{align}
(1-q)(q-p) \longrightarrow 0.
\end{align}
More generally, for fixed $p,q\in(0,1)$ with $p\neq q$, choose $\epsilon$ and then $\eta_0>0$ sufficiently small compared with $|(1-q)(q-p)|$.
The robust-witness assumption supplies a sufficiently small constant $c_0>0$, and the clustering error vanishes for sufficiently large $L$.
Equation~\eqref{eq:robust-final-error-bound} then gives a contradiction whenever $\eta\leq\eta_0$ and the channel depth is at most $c_0L$.
This proves the theorem.

\section{Proof of Theorem~\ref{thm:multiple-component}}
\label{app:multiple-component-proof}

In this appendix, we prove that two-point clustering and local decoding of the component labels rule out changes of the probability distribution by shallow local channels, except for permutations.
We also make the error bounds explicit when the number of components $K$ grows with the system size.

\subsection{Proof for fixed $K$}

Define $\omega_\alpha\equiv \mathcal E(\rho_\alpha)$.
For each component $\alpha$, let
\begin{align}
a_{\beta|\alpha}^{(i)}
\equiv
\Tr\!\left[
X_\beta^{(i)}\omega_\alpha
\right],
\qquad
i=1,2, \qquad \alpha,\beta=1,\cdots,K.
\end{align}
For fixed $\alpha$ and $i$, the numbers
$a_{\beta|\alpha}^{(i)}$ form a probability distribution over the
output label $\beta$.

The local distinguishing property implies
\begin{align}
\sum_{\beta=1}^K
\left|
\Tr\!\left[
X_\beta^{(i)}
\rho(\mathbf q)
\right]
-
q_\beta
\right|
\leq
2\epsilon_{\mathrm{dec}}.
\label{eq:multiple-component-target-marginal}
\end{align}
For two regions $R_1$ and $R_2$, define the agreement operator
\begin{align}
M_{\mathrm{ag}}
\equiv
\sum_{\beta=1}^K
X_\beta^{(1)}X_\beta^{(2)}.
\end{align}
Since the two measurements have disjoint supports,
\begin{align}
0 \leq M_{\mathrm{ag}} \leq I.
\end{align}
On each component state $\rho_\alpha$, the two local measurements
produce the same label $\alpha$ with probability $1-O(\epsilon_{\mathrm{dec}})$. Hence, we have
\begin{align}
\Tr\!\left[
M_{\mathrm{ag}}
\rho(\mathbf q)
\right]
=
1-O(\epsilon_{\mathrm{dec}}).
\label{eq:multiple-component-target-agreement}
\end{align}

Due to the output approximation, Eq.~\eqref{eq:multiple-component-target-agreement} gives
\begin{align}
\sum_{\alpha=1}^K
p_\alpha
\Tr\!\left[
M_{\mathrm{ag}}\omega_\alpha
\right]
=
1-O(\eta + \epsilon_{\mathrm{dec}}).
\label{eq:multiple-component-output-agreement}
\end{align}
Since every $\rho_\alpha$ has two-point clustering, the state $\omega_\alpha=\mathcal E(\rho_\alpha)$ also has two-point clustering as long as the backward light cones of $R_1$ and $R_2$ remain separated (by Lemma~\ref{lem:local-channel-clustering}). 
Therefore,
\begin{align}
\Tr\!\left[ M_{\mathrm{ag}}\omega_\alpha \right]
=
\sum_{\beta=1}^K
a_{\beta|\alpha}^{(1)} a_{\beta|\alpha}^{(2)}
+
O(\epsilon_{\mathrm{cl}})
\end{align}
where the factor of $K$ arising from the sum over outcomes is absorbed into the error bound.
Substituting this into Eq.~\eqref{eq:multiple-component-output-agreement}, we obtain
\begin{align}
\sum_{\alpha=1}^K
p_\alpha
\sum_{\beta=1}^K
a_{\beta|\alpha}^{(1)}
a_{\beta|\alpha}^{(2)}
=
1-O(\delta_K)
\label{eq:multiple-component-classical-agreement}
\end{align}
where $K$ is held constant.
We first consider the vanishing-error limit $\delta_K\to0$; the finite-error estimate will follow from the quantitative argument below.

For any two probability distributions $\mathbf x$ and $\mathbf y$, we have
\begin{align}
\sum_\beta x_\beta y_\beta
\leq
1,
\end{align}
with equality only when both distributions are concentrated on the same single outcome. 
Since each $p_\alpha$ is fixed and strictly positive, the
weighted average in Eq.~\eqref{eq:multiple-component-classical-agreement} can approach one only if each individual term approaches one. Hence, for every
$\alpha$,
\begin{align}
\sum_{\beta=1}^K
a_{\beta|\alpha}^{(1)}
a_{\beta|\alpha}^{(2)}
\longrightarrow
1.
\end{align}
It follows that, for each $\alpha$, there exists a label $f(\alpha)$ such that
\begin{align}
a_{\beta|\alpha}^{(1)}
=
a_{\beta|\alpha}^{(2)}
=
\delta_{\beta,f(\alpha)}
+
O(\delta_K)\rightarrow \delta_{\beta,f(\alpha)}.
\label{eq:multiple-component-deterministic-label}
\end{align}
Thus, each input component is mapped to a definite output label.

Finally we show that $f$ is a permutation. Eqs.~\eqref{eq:multiple-component-target-marginal}
and~\eqref{eq:multiple-component-deterministic-label} imply
\begin{align}
q_\beta
\longrightarrow
\sum_{\alpha:\,f(\alpha)=\beta}
p_\alpha.
\label{eq:multiple-component-pushforward}
\end{align}
Suppose that an output label $\beta$ had no preimage under $f$.
The sum on the right-hand side of Eq.~\eqref{eq:multiple-component-pushforward} would then vanish, implying $q_\beta=0$ in the limit. 
This contradicts the assumption $q_\beta>0$. 
Hence, every output label has at least one preimage, and $f$ is surjective.
This proves
\begin{align}
\mathbf q
\rightarrow
P\mathbf p.
\end{align}

\subsection{How large can $K$ be?}

In Theorem~\ref{thm:multiple-component}, the number of component states $K$ was assumed to be fixed. 
A natural question is how rapidly $K$ may grow with the system size while the obstruction continues to hold. 
We now make the dependence on $K$ explicit.

\subsubsection*{Constructing $f(\alpha)$}

Returning to Eq.~\eqref{eq:multiple-component-output-agreement},
the clustering error is accumulated over the $K$ outcomes of measurement. 
We therefore obtain
\begin{align}
\sum_{\alpha=1}^K
p_\alpha
\sum_{\beta=1}^K
a_{\beta|\alpha}^{(1)}
a_{\beta|\alpha}^{(2)}
=
1-O(\delta_K),
\end{align}
where
\begin{align}
\delta_K
\equiv
\eta
+
\epsilon_{\mathrm{dec}}
+
K\epsilon_{\mathrm{cl}}
\label{eq:many-component-error}
\end{align}
with $K$ factor restored. For each input component $\alpha$, define the agreement deficit
\begin{align}
\Delta_\alpha
\equiv
1-
\sum_{\beta=1}^K
a_{\beta|\alpha}^{(1)}
a_{\beta|\alpha}^{(2)}
\geq
0.
\end{align}
The preceding relation is equivalent to
\begin{align}
\sum_{\alpha=1}^K
p_\alpha\Delta_\alpha
=
O(\delta_K).
\label{eq:many-component-average-deficit}
\end{align}

Next, let us construct $f(\alpha)$. 
For each $\alpha$, let $f(\alpha)$ be an outcome maximizing $a_{\beta|\alpha}^{(1)}$. Since
\begin{align}
\sum_{\beta=1}^K
a_{\beta|\alpha}^{(1)}
a_{\beta|\alpha}^{(2)}
\leq
\max_\beta
a_{\beta|\alpha}^{(1)},
\end{align}
we have
\begin{align}
a_{f(\alpha)|\alpha}^{(1)}
\geq
1-\Delta_\alpha.
\end{align}
Moreover,
\begin{align}
1-\Delta_\alpha
=
\sum_{\beta=1}^K
a_{\beta|\alpha}^{(1)}
a_{\beta|\alpha}^{(2)} 
\leq
a_{f(\alpha)|\alpha}^{(2)}
+
\sum_{\beta\neq f(\alpha)}
a_{\beta|\alpha}^{(1)}
\leq
a_{f(\alpha)|\alpha}^{(2)}
+
\Delta_\alpha,
\end{align}
and thus
\begin{align}
a_{f(\alpha)|\alpha}^{(2)}
\geq
1-2\Delta_\alpha.
\end{align}
Hence, $a_{\beta|\alpha}^{(1)}$ concentrates on a particular label $\beta = f(\alpha)$, and $a_{\beta|\alpha}^{(2)}$ concentrates on the same label with $O(\Delta_{\alpha})$ deficit.
Here, it is convenient to introduce $\mathbf e_{f(\alpha)}$ which denote the probability distribution fully concentrated on the single outcome $f(\alpha)$, namely
\begin{align}
\bigl(\mathbf e_{f(\alpha)}\bigr)_\beta
=
\delta_{\beta,f(\alpha)}.
\end{align}
We then have
\begin{align}
\left\|
\mathbf a_\alpha^{(1)}
-
\mathbf e_{f(\alpha)}
\right\|_1
\leq
2\Delta_\alpha,
\qquad
\left\|
\mathbf a_\alpha^{(2)}
-
\mathbf e_{f(\alpha)}
\right\|_1
\leq
4\Delta_\alpha.
\end{align}

If
\begin{align}
p_{\min}
\equiv
\min_\alpha p_\alpha,
\end{align}
then Eq.~\eqref{eq:many-component-average-deficit} gives
\begin{align}
\Delta_\alpha
\leq
O\!\left(
\frac{\delta_K}{p_{\min}}
\right)
\end{align}
for every $\alpha$. Hence, all input components are mapped nearly
deterministically provided
\begin{align}
\delta_K
\ll
p_{\min}.
\label{eq:many-component-input-condition}
\end{align}

\subsubsection*{$f(\alpha)$ is permutation}

Define
\begin{align}
b_\beta
\equiv
\sum_{\alpha=1}^K
p_\alpha
a_{\beta|\alpha}^{(1)}
\end{align}
which is the label distribution obtained by measuring the channel output on $R_1$.
Also, define
\begin{align}
r_\beta
\equiv
\sum_{\alpha:\,f(\alpha)=\beta}
p_\alpha
\end{align}
as the distribution of $\mathbf p$ evolved under $f$. 
The output approximation and the local decoding condition imply
\begin{align}
\left\|
\mathbf b-\mathbf q
\right\|_1
=
O\!\left(
\eta+\epsilon_{\mathrm{dec}}
\right)
\end{align}
whereas 
\begin{align}
\left\|
\mathbf b-\mathbf r
\right\|_1
=
\left\|
\sum_{\alpha=1}^K
p_\alpha
\left(
\mathbf a_\alpha^{(1)}
-
\mathbf e_{f(\alpha)}
\right)
\right\|_1
\leq
\sum_{\alpha=1}^K
p_\alpha
\left\|
\mathbf a_\alpha^{(1)}
-
\mathbf e_{f(\alpha)}
\right\|_1
\leq
2
\sum_{\alpha=1}^K
p_\alpha\Delta_\alpha
=
O(\delta_K).
\end{align}
It follows that
\begin{align}
\left\|
\mathbf q-\mathbf r
\right\|_1
=
O(\delta_K).
\label{eq:many-component-pushforward-bound}
\end{align}
Importantly, there is no additional factor of $K$ in this bound. 

Finally, let
\begin{align}
q_{\min}
\equiv
\min_\beta q_\beta.
\end{align}
If some output label $\beta$ had no preimage under $f$, then
$r_\beta=0$, and Eq.~\eqref{eq:many-component-pushforward-bound}
would imply
\begin{align}
q_\beta
\leq
O(\delta_K).
\end{align}
Therefore, if
\begin{align}
\delta_K
\ll
q_{\min},
\label{eq:many-component-output-condition}
\end{align}
the map $f$ is a permutation, and thus
\begin{align}
\left\|
\mathbf q-P\mathbf p
\right\|_1
=
O(\delta_K).
\label{eq:many-component-permutation-bound}
\end{align}

\subsubsection*{How large $K$ can be?}

With the above error-analysis in hand, we can make an estimate of how large $K$ can be in order for the obstruction theorem to hold. 
For approximately uniform probability distributions,
\begin{align}
p_{\min},
q_{\min}
\sim
\frac{1}{K}.
\end{align}
The sufficient conditions Eqs.~\eqref{eq:many-component-input-condition} and
\eqref{eq:many-component-output-condition} therefore become
\begin{align}
K\eta
+
K\epsilon_{\mathrm{dec}}
+
K^2\epsilon_{\mathrm{cl}}
\ll
1.
\label{eq:many-component-growing-K-condition}
\end{align}
Hence, we obtain
\begin{align}
K \ll \frac{1}{\eta},\  \frac{1}{\epsilon_{\mathrm{dec}}} ,\  \frac{1}{\sqrt{\epsilon_{\mathrm{cl}}}}.
\end{align}
There is also a fundamental local-dimension constraint. 
A region $R$ with Hilbert-space dimension $d^{|R|}$ cannot reliably distinguish more than approximately $d^{|R|}$ labels. 
A local decoder for $K$ components therefore requires
\begin{align}
|R|
\gtrsim
\log_d K.
\end{align}

These bounds determine the regime in which the obstruction to linear interpolation applies. 
Equivalently, their contrapositive provides a necessary condition for avoiding the obstruction. 
Namely, if a family of probability distributions can be linearly interpolated efficiently by a finite-depth local quantum channel, then the number of component states $K$ must grow sufficiently rapidly with the system size. 
This suggests that physically realizable interpolation processes are likely to involve a large number of components rather than a small fixed mixture.

\mciteSetMidEndSepPunct{}{\ifmciteBstWouldAddEndPunct.\else\fi}{\relax}
\bibliographystyle{utphys}
\bibliography{ref.bib}{}
\end{document}